\documentclass[11pt]{article}
\usepackage[margin=1in]{geometry}

\usepackage{booktabs}
\usepackage{amsmath}
\usepackage{amssymb}
\usepackage{xspace}
\usepackage{tcolorbox}
\usepackage{subcaption}
\usepackage{balance}
\usepackage{url}

\newif\ifshownotes \shownotestrue
\ifshownotes
  \newcommand{\todo}[1]{{\color{red}\textbf{[TODO:} #1\textbf{]}}}
  \newcommand{\authq}[1]{{\color{blue}\textbf{[Q:} #1\textbf{]}}}
\else
  \newcommand{\todo}[1]{}
  \newcommand{\authq}[1]{}
\fi

\newcommand{\sys}{\textsc{PanDEMonium}\xspace}
\newcommand{\bp}{BP\xspace}
\newcommand{\bpsys}{BP+\textsc{PanDEMonium}\xspace}
\newcommand{\relay}{Relay-BP\xspace}
\newcommand{\relaysys}{Relay-BP+\textsc{PanDEMonium}\xspace}
\newcommand{\osd}{BP+OSD\xspace}
\newcommand{\osdsys}{BP+OSD+\textsc{PanDEMonium}\xspace}
\newcommand{\gari}{GARI\xspace}
\newcommand{\garisys}{GARI+\textsc{PanDEMonium}\xspace}

\newcommand{\pr}{\pi}                 

\newcommand{\bb}[3]{$[[#1,#2,#3]]$}

\makeatletter
\newcommand{\runin}[1]{\@startsection{paragraph}{4}{\z@}
  {-.5\baselineskip \@plus -2\p@ \@minus -.2\p@}{-3.5\p@}{\normalfont\upshape\bfseries}*{#1}}
\makeatother

\definecolor{obsaccent}{HTML}{2F5D8C}
\newcounter{observation}
\newtcolorbox{obsbox}{colback=obsaccent!8, colframe=obsaccent, boxrule=0pt, leftrule=2.5pt,
  sharp corners, left=6pt, right=6pt, top=3pt, bottom=3pt, before skip=5pt, after skip=5pt}
\newenvironment{observation}
  {\refstepcounter{observation}\begin{obsbox}{\color{obsaccent}\textbf{Observation~\theobservation.}}~}
  {\end{obsbox}}

\AtBeginDocument{%
  \setlength{\parfillskip}{0pt plus 0.5\linewidth}%
  \setlength{\emergencystretch}{1.5em}%
}

\newcommand{\iterReductionBpAllcodes}{65\%}  
\newcommand{\averageLerBp}{7\%}  
\newcommand{\averageLerBpEns}{3\%}  
\newcommand{\iterReductionBposd}{64\%}  
\newcommand{\averageLerBposd}{0.65\%}  
\newcommand{\averageLerBposdEns}{0.48\%}  
\newcommand{\iterReductionGariOne}{31\%}  
\newcommand{\averageLerGariOne}{3.8\%}  
\newcommand{\averageLerGariOneEns}{3.1\%}  
\newcommand{\iterReductionGariEight}{16\%}  
\newcommand{\averageLerGariEight}{3\%}  
\newcommand{\averageLerGariEightEns}{3\%}  

\title{\sys{}: Parallel Perturbed Detector Error Models for Fast and Accurate Decoding in Quantum Error Correction}
\date{}

\author{
  Nicholas S. DiBrita \\ Rice University \\ Houston, TX, USA \\
  \and
  Ben Lindenbaum \\ Rice University \\ Houston, TX, USA \\
  \and
  Jason Ludmir \\ Rice University \\ Houston, TX, USA \\
  \and
  David A. Román-García \\ Rice University \\ Houston, TX, USA \\
  \and
  Jack Lange \\ Oak Ridge National Laboratory \\ Oak Ridge, TN, USA \\
  \and
  Tirthak Patel \\ Rice University \\ Houston, TX, USA \\
}

\begin{document}

\maketitle
\begin{abstract}

Quantum error correction needs a classical decoder that keeps pace with the hardware, so that errors do not accumulate while qubits wait for corrections. Belief propagation (BP) decoders are fast, but on many codes they converge slowly or get trapped in cycles, and their accurate variants, Relay-BP and BP+OSD, fix this with serial work that lengthens decoding. This work presents \sys, which makes any BP-family decoder embarrassingly parallel: it runs $K$ unmodified copies of the decoder, each initialized with its own seeded perturbation of the detector error model (DEM) priors, and returns the first correction that satisfies the syndrome. Across bivariate-bicycle, surface, and color codes, \sys reduces BP's mean iterations by \iterReductionBpAllcodes{} and its logical error rate from \averageLerBp{} to \averageLerBpEns{} per round, and it reduces the iterations of Relay-BP and BP+OSD by 47--65\% and \iterReductionBposd{} at an equal or lower logical error rate (LER). It also speeds up GARI, which already races decoders in parallel, by \iterReductionGariEight{} at a similar LER. These gains hold under iteration limits, at reduced precision, and on syndromes measured on IQM and Quantinuum quantum computers. \sys{}'s code and data are available at \url{https://github.com/positivetechnologylab/PanDEMonium}.

\end{abstract}

\section{Introduction}
\label{sec:introduction}

Quantum computers will only run useful programs once quantum error correction (QEC) suppresses their physical error rates by many orders of magnitude~\cite{fowler2012surface,google2025below}. QEC encodes logical qubits redundantly, measures parity checks every round, and relies on a classical ``decoder'' to infer the errors from these measurements. The decoder is a real-time system: the hardware produces a new round of syndrome data at a fixed rate, and if the decoder falls behind, a backlog accumulates that slows the entire computation~\cite{terhal2015quantum,holmes2020nisq}. Consequently, a decoder must be provisioned for its slowest decodes rather than its average one, which makes QEC decoding a tail-latency problem~\cite{battistel2023realtime}. This problem is becoming more pressing as the field moves from the surface code to quantum low-density parity-check (LDPC) codes, such as bivariate-bicycle (BB) codes, which protect the same logical qubits with about $10\times$ fewer physical qubits~\cite{bravyi2024high} but cannot be decoded by the fast matching decoders built for the surface code.

Belief propagation (BP) has been proposed as a candidate decoder for these codes. It runs on any code, performs a fixed amount of work per iteration, and can update every node of the code's graph independently on parallelized hardware. As such, its latency is determined by its number of iterations. Unfortunately, BP struggles with quantum codes: degeneracy and short cycles in the code's graph trap it in oscillations, so under realistic circuit-level noise, it converges slowly on many syndromes and never converges on others~\cite{poulin2008iterative,roffe2020decoding}. More advanced variants of BP fix this by adding serial work. BP+OSD falls back to Gaussian elimination whenever a shot fails to converge, which is cubic time~\cite {panteleev2021degenerate}, and \relay, a leading decoder for BB codes, chains hundreds of memory-augmented BP runs one after another~\cite{muller2025relay}. While both improve upon the convergence properties of standard BP, adding additional serial work can negatively impact latency.

We observe that BP's trajectory is highly sensitive to its initialization, namely, the prior error probabilities of the detector error model (DEM) used to initialize the decoder. Two copies of BP whose priors differ only slightly often converge at very different times on the same syndrome, and one may converge where the other never does. This sensitivity is usually treated as a weakness, requiring precise calibration to overcome. We instead treat it as a source of parallelism: if several copies of a decoder start from slightly different priors and run side by side, the first one to find a valid correction can answer for all of them. The idea of perturbing an iterative BP decoder has been explored in prior literature~\cite{poulin2008iterative}. Earlier work retries a failed decode sequentially with perturbed priors~\cite{poulin2008iterative,wang2012enhanced}; 
concurrent work either modifies a sparse, adaptively chosen subset of BP
priors within one sequential decode~\cite{ye2026priortilt} or chains BP
attempts whose priors are blended with the previous attempt's
posteriors~\cite{cai2026ditheredbeliefpropagationrealtime}. In this work, we deploy perturbed-prior decoders in parallel to reduce decoding latency for BP-family decoders, particularly for hard syndromes that dominate the latency tail, without modifying the decoders' inner workings or sacrificing accuracy.

Parallelized ensemble decoding has already been shown to be a promising avenue for improving decoder performance. In a parallel ensemble, multiple decoders are deployed to decode an error syndrome, and an answer is chosen based on the results of one or more ensemble members. For the surface code, ensemble techniques for matching
decoders built on perturbed priors have been developed: Harmony pools the outputs
of correlated-matching members whose error probabilities are
perturbed~\cite{shutty2024efficient}, and Libra merges such members by matching
synthesis~\cite{jones2024improvedaccuracydecodingsurface}. However, these methods are not directly applicable to certain codes, such as BB and related variants. Parallel races with first-valid selection also exist: GARI races min-sum decoders with randomized
update schedules on a rewired graph~\cite{maan2026decoding}, BP-SF launches BP trials on flipped syndromes in parallel after a failed BP attempt~\cite{wang2026BPSF}, and NAED races Tanner-forest decoders whose column scores carry random noise~\cite{bhattacharyya2026highlyaccuratefastdecoding}. Concurrent work has explored racing OSD beam searches over randomly jittered column orderings~\cite{howe2026tcbpjobsgpuacceleratedquantumerror}. Each of these introduces variability into part of the decoding pipeline, and then executes the resulting variants side by side, combining their outputs by
pooling, synthesis, lowest-cost selection, or first-valid selection. \emph{In this work, we explore whether perturbed priors alone, applied
to an unmodified BP-family decoder, form a general way to parallelize it and decrease latency. Our methodology leaves the decoder itself untouched, allowing it to compose with memory, post-processing, graph rewiring, and other BP enhancements. Our
study investigates this ensembling for several base decoders, code families, numerical
precisions, and two quantum hardware platforms.}

To this end, we present \sys, a decoder-agnostic technique that makes any BP-family decoder embarrassingly parallel. \sys gives each of $K$ unmodified copies (``members'') of a base decoder its own perturbation of the DEM priors, broadcasts every syndrome to all members, and returns the first correction that satisfies the syndrome. The members share no state until selection, so they map directly onto parallel processing units. We evaluate \sys with four base decoders (BP, \relay, \gari~\cite{maan2026decoding}, and \osd) on nine BB, surface, and color codes under simulated circuit-level noise, and on syndromes we measured on IQM and Quantinuum quantum computers.

\vspace{3mm}
\runin{Our results reveal the following insights:}
\begin{enumerate}
  \item \sys turns plain BP into a decoder that is both faster and more accurate. Across all nine codes, \bpsys lowers the average logical error rate (LER) of BP from \averageLerBp{} to \averageLerBpEns{} per round, by up to $26\times$ on BB codes, and reduces its mean iterations by \iterReductionBpAllcodes{}; on \bb{72}{12}{6}, it matches \osd without any post-processing (RQ1, RQ4).
  \item \sys composes with state-of-the-art decoders: on \bb{72}{12}{6}, it reduces the mean iterations of \relay by 47--65\% on average and those of just the BP stage of \osd by \iterReductionBposd{}, at an equal or lower LER (RQ2, RQ3).
  \item \sys improves even \gari, a decoder that already races members with randomized schedules in parallel: with the same eight members, \garisys needs \iterReductionGariEight{} fewer iterations at a similar LER, so perturbed priors complement, rather than replace, the diversity that a parallel decoder already has (RQ4).
  \item Under a fixed iteration limit, \bpsys is more accurate than BP at every limit, and it surpasses BP's 1,000-iteration accuracy within 10 iterations on the surface codes and within 100 iterations on the color codes, which allows a real-time decoder to be provisioned for a much tighter per-round budget at the same accuracy (RQ5).
  \item The gains of \sys hold down to 5-bit integer arithmetic when the range of the LLRs is fixed, indicating further space and time savings, whereas with a fixed resolution, the range of a 5-bit format saturates and BP itself fails (RQ6).
  \item The perturbation size must scale with the physical error rate, because circuit-level priors do; within its best range, the simplest zero-mean uniform perturbation performs as well as a Gaussian one and one-sided ones, so only one constant needs tuning (RQ7).
  \item \sys improves decoding of syndromes that we collected from real quantum computers: it lowers the LER of BP by 22--26\% on IQM (superconducting-qubit hardware) surface-code syndromes and by $6.5\times$ on Quantinuum (trapped-ion hardware) color-code syndromes, and it makes \relay $1.5$--$1.9\times$ faster at the same accuracy, whereas on the color code it trades some accuracy of \osd for speed (RQ8, RQ9).
  \item Four members capture 81--90\% of the LER reduction of eight members, so a small ensemble suffices for achieving performance gains on small codes, whereas the large BB codes keep improving up to eight members, the largest ensemble that we evaluate (RQ10).
\end{enumerate}

\section{Brief and Relevant Background}
\label{sec:background}

\subsection{Quantum Error Correction and the Real-Time Decoding Problem}\label{sec:bg-qec}

Qubits are fragile: today's best processors reach physical error rates of about $10^{-3}$ per two-qubit operation~\cite{google2025below,bravyi2024high}, whereas large applications need logical error rates of $10^{-10}$ or lower~\cite{fowler2012surface}. Quantum error correction (QEC) closes this gap by encoding a few logical qubits redundantly into many physical qubits, much as ECC protects DRAM~\cite{nielsen2010quantum,terhal2015quantum}. Because a quantum state cannot be read without being destroyed, the system never observes its data qubits directly; instead, it repeatedly measures parity checks over small groups of them. These parity measurements are repeated over many rounds to allow for continuous, corrected operation of the quantum device~\cite{gottesman1997stabilizer,dennis2002topological}. The check outcomes form the ``syndrome'', and a classical ``decoder'' must infer from it a correction that undoes the error.

\begin{figure}[t]
  \centering
  \includegraphics[width=0.99\linewidth]{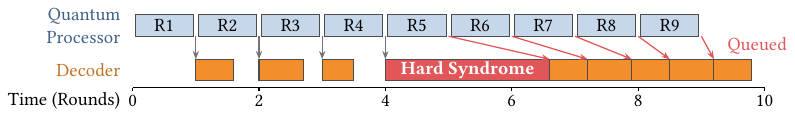}
  \vspace{-5mm}
  \caption{A single slow decode delays every later syndrome round, so a real-time decoder must be provisioned for its latency tail in addition to its mean, which makes decoding a tail-latency problem.}
  \label{fig:bg-backlog}
  \vspace{-4mm}
\end{figure}

The decoding process runs under a hard real-time constraint. The hardware produces a new round of syndrome data at a fixed rate and cannot pause while the decoder catches up, because idle qubits keep accumulating errors~\cite{battistel2023realtime}. If the decoder falls behind, a backlog accumulates, and since logical operations must wait for decoding results, the backlog slows the computation exponentially~\cite{terhal2015quantum,holmes2020nisq}. As Fig.~\ref{fig:bg-backlog} shows, even when the typical decode finishes well within one round, one hard syndrome queues every later round behind it. Consequently, the decoder must be provisioned for the high percentiles of its latency distribution, which casts QEC decoding as a tail-latency problem~\cite{das2022afs}.

\subsection{Surface, Color, and Bivariate-Bicycle Codes}\label{sec:bg-bb}

We write $[[n_{\mathrm{q}}, k, d]]$ for a code that encodes $k$ logical qubits into $n_{\mathrm{q}}$ data qubits with distance $d$, the minimum number of faults that cause an undetected logical error. We study three code families. The rotated surface code encodes one logical qubit into $d^2$ data qubits with weight-four checks on a planar grid~\cite{fowler2012surface}, and the triangular color code encodes one logical qubit into $(3d^2+1)/4$ data qubits with weight-four and weight-six checks~\cite{bombin2006topological}; both already run on superconducting and trapped-ion hardware~\cite{google2025below,ryananderson2021realization}. Bivariate-bicycle (BB) codes are quantum LDPC codes built from two polynomials in commuting cyclic shifts, with checks of weight six~\cite{bravyi2024high,breuckmann2021quantum}. They encode many logical qubits per block: the \bb{144}{12}{12} code protects 12 logical qubits with 288 physical qubits, about $10\times$ fewer than surface codes need for the same protection~\cite{bravyi2024high}. However, their long-range checks create many short cycles in the code's graph and rule out the matching decoders used for the surface code~\cite{higgott2025sparse}. BP-family decoders, in contrast, apply unchanged to all three families.

\subsection{Circuit-Level Noise and Detector Error Models}\label{sec:bg-dem}

Under ``circuit-level noise'', every gate, idle step, reset, and measurement of the syndrome-extraction circuit fails with a probability set by the physical error rate $p$, and a fault can flip several checks across several rounds~\cite{dennis2002topological,fowler2012surface}. Stim compiles this behavior into a detector error model (DEM)~\cite{gidney2021stim,derks2025designing}. A ``detector'' is a parity of measurement outcomes that is deterministic without faults, and an ``observable'' reveals the state of a logical qubit. The DEM lists $n$ independent error ``mechanisms''; mechanism $v$ fires with prior probability $\pr_v$ and flips a fixed set of detectors and observables.

\begin{figure}[t]
  \centering
  \begin{subfigure}[t]{0.60\linewidth}
    \centering
    \includegraphics[width=0.99\linewidth]{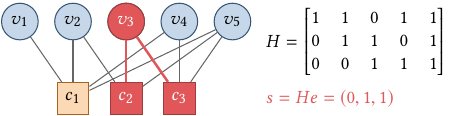}
    \caption{A toy DEM as a Tanner graph.}
    \label{fig:bg-dem}
  \end{subfigure}\hfill
  \begin{subfigure}[t]{0.39\linewidth}
    \centering
    \includegraphics[width=0.99\linewidth]{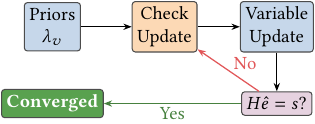}
    \caption{The BP decoding loop.}
    \label{fig:bg-bp}
  \end{subfigure}
  \vspace{-4mm}
  \caption{BP decodes a DEM by passing messages on its Tanner graph until the correction reproduces the syndrome, so its latency is the number of loop iterations. In (a), mechanism $v_3$ (red) fires and flips detectors $c_2$ and $c_3$, and mechanism $v_5$ flips three detectors, making the DEM a hypergraph.}
  \label{fig:bg-dem-bp}
  \vspace{-5mm}
\end{figure}

We collect the DEM into a check matrix $H \in \mathbb{F}_2^{r \times n}$ over $r$ detectors, an observable matrix $O \in \mathbb{F}_2^{k \times n}$, and a prior vector $\boldsymbol{\pr} \in (0,1)^n$. An error $e \in \mathbb{F}_2^n$ produces the syndrome $s = He$ and the observable flips $\ell = Oe$ (Fig.~\ref{fig:bg-dem}). The decoder receives $s$, $H$, and $\boldsymbol{\pr}$ and returns a correction $\hat e$, and it succeeds when $H\hat e = s$ and $O\hat e = \ell$. Note that many distinct corrections have the same logical effect, a property called ``degeneracy''~\cite{poulin2008iterative}. Real DEMs are large (e.g., 16,164 mechanisms for the \bb{72}{12}{6} BB code), and their priors are far from uniform: each component of a two-qubit depolarizing channel has prior $p/15$, whereas a measurement flip has prior close to $p$. This heterogeneity governs how \sys sizes its perturbations (Sec.~\ref{sec:design-sizing}).

\subsection{Belief Propagation and BP+OSD Decoding}\label{sec:bg-bp}

BP is an iterative message-passing algorithm on the DEM's Tanner graph, with one variable node per mechanism and one check node per detector~\cite{gallager1962low,pearl1988probabilistic,kschischang2001factor}. Each variable starts from its prior log-likelihood ratio (LLR) $\lambda_v = \log\bigl((1-\pr_v)/\pr_v\bigr)$, and in every iteration checks and variables exchange messages (Fig.~\ref{fig:bg-bp}). We use normalized min-sum BP~\cite{chen2002near} with all nodes updating simultaneously:
\begin{equation}\label{eq:minsum}
m_{c\to v} = (-1)^{s_c}\,\alpha \prod_{v' \in N(c)\setminus v} \operatorname{sgn}(m_{v'\to c}) \min_{v' \in N(c)\setminus v} |m_{v'\to c}|, \qquad
m_{v\to c} = \lambda_v + \sum_{c' \in N(v)\setminus c} m_{c'\to v},
\end{equation}
where $N(\cdot)$ denotes graph neighbors and $\alpha \le 1$ is a normalization factor. After each iteration, BP forms the posterior $\Lambda_v = \lambda_v + \sum_{c \in N(v)} m_{c\to v}$ and the hard decision $\hat e_v = [\Lambda_v < 0]$, and it stops when $H\hat e = s$ (``converged'') or at an iteration cap. Because each iteration performs the same work and all node updates within it are independent, BP's latency is proportional to its iteration count; we therefore measure latency in BP iterations throughout this work, a metric that is independent of any particular implementation.

Unfortunately, degeneracy makes BP split its belief among equally likely corrections and oscillate, and short cycles form ``trapping sets'' in which it stalls~\cite{poulin2008iterative,raveendran2021trapping}, so BP often fails under circuit-level noise~\cite{roffe2020decoding}. The two most widely used remedies add serial work. BP with ordered-statistics decoding (\osd) falls back, whenever BP fails, to Gaussian elimination over the mechanisms that BP considers most reliable, which costs $O(n^3)$ time~\cite{panteleev2021degenerate,fossorier1995soft}. \relay modifies BP itself, as we describe next.

\subsection{Relay-BP}\label{sec:bg-relay}

\relay~\cite{muller2025relay} is the most accurate BP decoder for BB codes. It replaces each prior LLR at iteration $t$ with a memory term that blends the prior with the previous posterior,
\begin{equation}\label{eq:memory}
\tilde\lambda_v^{(t)} = (1-\gamma_v)\,\lambda_v + \gamma_v\,\Lambda_v^{(t-1)},
\end{equation}
where the memory strength $\gamma_v$ damps oscillations when positive and breaks symmetric traps when negative~\cite{kuo2022exploiting}. \relay first runs a ``pre-leg'' with a uniform strength $\gamma_0$, and then up to $R$ ``relay legs'', each with fresh random strengths $\gamma_v \sim U[a,b]$ and each starting from the previous leg's posteriors. Whenever one of the relay legs converges, that solution is saved, keeping at most $S$ solutions. Afterward, potential solutions are each scored by the weight $W(\hat e) = \sum_{v:\hat e_v = 1} \lambda_v$ and \relay returns the solution with the lowest weight, which is the most likely correction among those that it found.

\begin{figure}[t]
  \centering
  \includegraphics[width=0.99\linewidth]{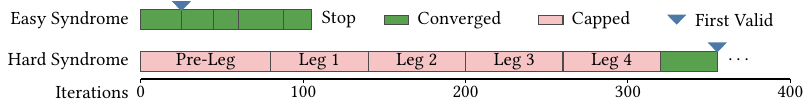}
  \vspace{-4mm}
  \caption{\relay chains memory-BP legs with fresh restarts, so an easy syndrome finds a valid correction within the pre-leg, whereas a hard syndrome exhausts several capped legs first, resulting in long latencies.}
  \label{fig:bg-relay}
  \vspace{-5mm}
\end{figure}

\relay's legs run one after another (Fig.~\ref{fig:bg-relay}). In our configuration (Table~\ref{tab:decoder-config}), an easy syndrome finds a valid correction within the 80-iteration pre-leg, whereas a hard one can consume up to $80 + 300 \times 60 = 18{,}080$ iterations, a spread of more than $200\times$. In other words, \relay is already an ensemble of BP decoders, but a sequential one, so its diversity lengthens rather than shortens the latency of the hard syndromes that set the tail.

\subsection{GARI}\label{sec:bg-gari}

Graph augmentation and rewiring for inference (\gari)~\cite{maan2026decoding} targets correlated errors arising from circuit-level noise in BB codes. A Y-type error flips both X and Z checks, which creates short cycles of length four in the DEM's Tanner graph, and such cycles are a main cause of BP's oscillations. \gari therefore transforms the DEM to eliminate the 4-cycles that involve Y-type errors while preserving the equivalence of the decoding problem, and it decodes the transformed graph with normalized min-sum BP under a hybrid serial-layered schedule, in which each iteration sweeps through the graph in a fixed order rather than updating all nodes at once. To shorten its latency, \gari runs an ensemble of decoders with randomized update schedules in parallel and stops as soon as one of them converges, and B\'ascones et al.\ realized this ensemble on an FPGA~\cite{bascones2026scalable}. In other words, \gari is a parallel ensemble, but its members differ only in their schedules, and each of its serial iterations does different work than an iteration of plain BP, BP+OSD, and Relay-BP, so we compare \gari only with its own \sys version.

\section{Motivation for \sys{}}
\label{sec:motivation}

\runin{BP's Latency is Set by a Few Hard Syndromes.} Because BP does a fixed amount of work per iteration, its decoding latency is its iteration count, and the provisioning of a real-time decoder is set by the high percentiles of that count (Sec.~\ref{sec:bg-qec}). Under circuit-level noise, these percentiles are dominated by a small fraction of hard syndromes. Most syndromes converge within a few iterations, whereas the hard ones trap BP in oscillations, run to the iteration cap, and then either fail outright or hand the problem to a slower fallback. Consequently, a decoder that is fast on average can still be slow at the percentiles that set provisioning, and the same hard syndromes that inflate the tail also cause most logical errors. Poor convergence can also result from the DEM used to run BP being mismatched from the error characteristics of the actual hardware, which can occur due to qubit drift and other noise effects~\cite{gong2024toward}. Any technique that targets these syndromes, therefore, improves both latency and accuracy.

\runin{Existing Remedies Serialize the Extra Work.} The accurate BP variants handle hard syndromes by spending more work on them, but they spend it in series. \osd runs Gaussian elimination after BP fails, which costs $O(n^3)$ time on DEMs with $10^4$ to $10^5$ mechanisms~\cite{panteleev2021degenerate}. \relay restarts BP with new memory strengths, leg after leg, so a hard syndrome can consume more than $200\times$ the iterations of an easy one (Sec.~\ref{sec:bg-relay}). Sequential retries with perturbed priors follow the same pattern~\cite{poulin2008iterative}. In every case, BP's per-iteration parallelism is used within a single decoding attempt, but the attempts themselves wait on each other, so the extra work directly increases the latency of the hardest syndromes.

\runin{Opportunity: Run the Attempts in Parallel.} BP's trajectory depends sensitively on its initialization: the priors set the initial messages and enter every variable update (Eq.~\ref{eq:minsum}), so a small change to the priors can steer BP around a trapping set that would otherwise hold it. Hence, copies of the same decoder that start from slightly different priors behave like different decoding attempts, and they can run side by side rather than one after another.
The cost is up to $K\times$ more total work across $K$ parallel units, which is cheap relative to the serial work that \relay and \osd already spend. \sys turns this opportunity into a decoder-agnostic technique (Sec.~\ref{sec:design}), and our evaluation measures the latency and accuracy gains it achieves for each base decoder (Sec.~\ref{sec:eval}).

\section{\sys{}'s Design and Implementation}
\label{sec:design}

\begin{figure}[t]
  \centering
  \includegraphics[width=0.99\linewidth]{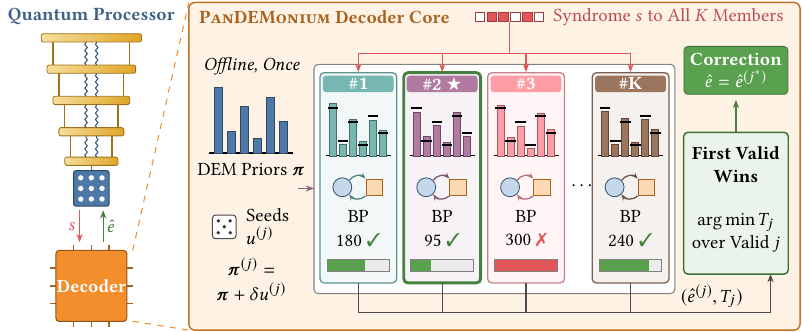}
  \vspace{-3mm}
  \caption{\sys races $K$ unmodified copies of a BP-family decoder that differ only in their perturbed DEM priors, and it returns the first correction that satisfies the syndrome, thus reducing decoding latency.}
  \label{fig:overview}
  \vspace{-5mm}
\end{figure}

\begin{figure}[t]
  \centering
  \includegraphics[width=0.99\linewidth]{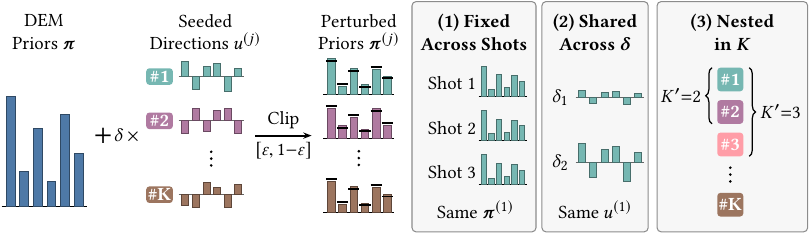}
  \vspace{-3mm}
  \caption{Each member adds a seeded direction to the DEM priors once, offline, so its priors are fixed across shots, share one direction across perturbation sizes, and nest across ensemble sizes.}
  \label{fig:priors}
  \vspace{-5mm}
\end{figure}


\sys turns any BP-family decoder into a parallel ensemble by changing only how each copy is initialized. Fig.~\ref{fig:overview} shows the full pipeline. The quantum processor streams syndromes to the classical decoder, and inside the decoder \sys runs $K$ ``members'', each an unmodified copy of the same base decoder (e.g., min-sum BP, \relay, \gari, or \osd). Offline, \sys gives member $j$ its own perturbed prior vector $\boldsymbol{\pr}^{(j)}$, which the member converts into the prior LLRs $\lambda^{(j)}_v = \log\bigl((1-\pr^{(j)}_v)/\pr^{(j)}_v\bigr)$ that initialize BP (Sec.~\ref{sec:bg-bp}). Online, every member receives the same syndrome $s$ and decodes it independently, and a selector returns the first correction $\hat e^{(j)}$ that satisfies $H\hat e^{(j)} = s$. Members share no state until selection, so they map directly onto $K$ parallel processing units with no communication between them.

We choose the priors as the source of diversity for three reasons. First, the priors are the only per-mechanism input to BP: they set the initial messages and enter every variable update (Eqs.~\ref{eq:minsum} and~\ref{eq:memory}), so a small change can steer BP onto a different trajectory around a trapping set. Second, perturbing the priors leaves the check matrix $H$ untouched, so any correction that a member validates against its own DEM also satisfies the syndrome of the original DEM; a perturbed member can return a less likely correction, but never an inconsistent one. Third, the priors are an input rather than part of the algorithm, so \sys requires no change to the base decoder and composes with every BP variant, including those with memory, disorder, randomized schedules, or post-processing; with a post-processing base decoder such as \osd, each member runs its post-processing on its own perturbed reliabilities whenever its BP stage fails. As a result, the base decoder alone determines each member's accuracy and per-iteration cost, whereas \sys determines how many members run and which one answers.

In our evaluation of \sys, we focus on the ``parallel latency''. This parallel latency $T_{j^*}$ is the iteration count of the first returned member, which is the decoding latency when the $K$ members run on $K$ parallel units with a fixed cost per iteration. Iterations are equivalent when comparing base decoders to ensembled decoders; since each ensemble member runs the same base decoder, each iteration requires the same amount of time. Note that iterations are not equivalent across different base decoders because their update rules and schedules differ; for instance, an iteration of \gari is a serial sweep over the graph rather than a single parallel update.

\subsection{Constructing the Perturbed Priors}\label{sec:design-construct}

\sys draws one ``direction'' $u^{(j)} \in [-1,1]^n$ per member, with each entry sampled independently from $U(-1,1)$ by a seeded generator, and scales all directions by a single ``perturbation size'' $\delta$. Member $j$ then receives the priors
\begin{equation}\label{eq:perturb}
\boldsymbol{\pr}^{(j)} = \operatorname{clip}\bigl(\boldsymbol{\pr} + \delta\,u^{(j)},\ \varepsilon,\ 1-\varepsilon\bigr), \qquad \varepsilon = 10^{-12},
\end{equation}
where the clip keeps every prior a valid probability (Fig.~\ref{fig:priors}). We find that uniform directions work as well as the alternatives we tested, within the spread over seeds (RQ7). Because the directions depend only on the seed and the number of mechanisms $n$, \sys computes all $K$ prior vectors once per DEM, before decoding begins, and it stores one prior vector per member, which is small compared with the check matrix that every member already holds.

This construction gives \sys properties that simplify both deployment and analysis. Namely, the priors are fixed across shots, so each member is itself fixed and does not change shot-to-shot: the same syndrome always yields the same correction and iteration count, making the ensemble reproducible and allowing a hardware decoder to load the priors once at the beginning of the experiment. 

\subsection{Selecting the Winning Member}\label{sec:design-select}

\begin{figure}[t]
  \centering
  \includegraphics[width=0.95\linewidth]{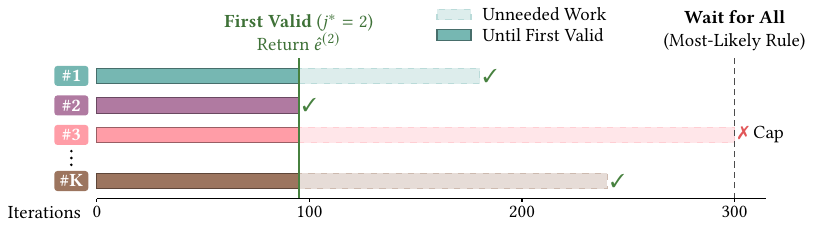}
  \vspace{-4mm}
  \caption{Returning the first valid member ends decoding as soon as any member converges, whereas a most-likely rule must wait for the slowest member, including members that never converge.}
  \label{fig:select}
  \vspace{-5mm}
\end{figure}

Each member $j$ returns a correction $\hat e^{(j)}$ and its iteration count $T_j$. We call member $j$ ``valid'' when its correction satisfies the syndrome, and we write the set of valid members as $\mathcal{V} = \{j : H\hat e^{(j)} = s\}$. \sys returns the correction $\hat e^{(j^*)}$ of the fastest valid member (Fig.~\ref{fig:select}):
\begin{equation}\label{eq:select}
j^* = \arg\min_{j \in \mathcal{V}} T_j,
\end{equation}
breaking ties in favor of the lowest member index so that the result is deterministic. If $\mathcal{V}$ is empty, every member has exhausted its iteration cap, \sys declares a decoding failure, and the parallel latency equals the cap. We test validity against the syndrome rather than against BP convergence, so a member whose base decoder completes a non-converged run with post-processing (e.g., \osd) can still win. For base decoders without post-processing, such as plain BP and \relay, validity and convergence coincide, so the first valid member is simply the first member to converge.

This ``first valid'' rule targets latency rather than likelihood. An alternative ``most-likely'' rule would return the valid correction with the lowest weight $W(\hat e^{(j)}) = \sum_{v:\hat e^{(j)}_v = 1} \lambda_v$ under the unperturbed priors, which undoes any bias that a perturbation introduces. However, the most-likely rule must wait for every member to finish, including members that never converge, so its latency equals the slowest-member latency $\max_j T_j$ rather than $T_{j^*}$ (Fig.~\ref{fig:select}). We adopt the first-valid rule because tail latency sets the provisioning of a real-time decoder (Sec.~\ref{sec:bg-qec}). Because the first valid member may return a less likely correction than the slowest member would, the first-valid rule could, in principle, raise the LER; Sec.~\ref{sec:eval} quantifies this effect. Note that $T_j$ counts all iterations that member $j$ performs before it returns, because each member runs its base decoder unchanged; for \relay, this includes the legs that it runs after its first converged leg.

\subsection{Sizing the Perturbation}\label{sec:design-sizing}

The perturbation size $\delta$ controls a trade-off. A larger $\delta$ makes members more different from one another, which spreads their convergence times and shortens the race, whereas a smaller $\delta$ keeps each member's model closer to the true DEM, which protects the LER. Importantly, the right $\delta$ depends on the physical error rate, because every circuit-level prior scales with $p$ (Sec.~\ref{sec:bg-dem}). A fixed $\delta$ that suits a high $p$ is too large at a low $p$: wherever $\delta$ exceeds a prior, a negative direction entry drives that prior to the clip value $\varepsilon$, and BP then treats the mechanism as impossible, which effectively removes it from the member's DEM. Conversely, a fixed $\delta$ that suits a low $p$ is too small at a high $p$, where it leaves the members nearly identical. \sys generally scales the perturbation with the physical error rate, $\delta \approx p$, although it is possible to tune $\delta$ to increase the performance gain. RQ7 compares the distributions from which the directions are drawn, and explores tuning $\delta$ for the surface code.

\subsection{Implementation}\label{sec:impl}

\subsubsection{Decoder Backends}\label{sec:impl-decoders}

We implement \sys as a thin wrapper around a common decoder abstraction, so any backend that accepts a prior vector and a syndrome can serve as a member of it. Our primary backend is the Rust implementation of \relay (\texttt{relay\_bp}) in double precision. The same abstraction also wraps a Rust min-sum BP decoder, \osd from the \texttt{ldpc} package~\cite{roffe2020decoding}, a normalized min-sum implementation of \gari on its rewired DEM, and a NumPy reference BP decoder. To validate the Rust backend, we wrote a Python reference implementation of \relay and confirmed that the two agree shot-by-shot. The Rust backend also supports single- and half-precision, as well as scaled-integer arithmetic, which we use to study \sys at reduced numerical precision (RQ6).

Our software implementation runs the $K$ members of each shot one after another and records each member's correction and its iteration count, $T_j$. We then compute the parallel latency $T_{j^*}$ from Eq.~\ref{eq:select} and the total work $\sum_j T_j$ from these per-member records. This approach models $K$ parallel units with a fixed cost per iteration, without requiring parallel hardware, and it makes the iteration counts independent of the machine on which we collect them. Note that the wall-clock time of our implementation therefore measures total work rather than parallel latency, which is why we report iterations.

\subsubsection{Benchmark Harness}\label{sec:impl-harness}

We built a resumable benchmark harness on top of Stim and Sinter~\cite{gidney2021stim}, in which Stim samples syndromes from each circuit and a custom \texttt{sinter.Sampler} decodes them with any configured decoder. The harness splits the shots for each pair of circuits and configurations into pieces that run as a Slurm job array and merge into a single set of statistics, so an interrupted job resumes from its last completed piece. The harness also accepts syndromes recorded on quantum hardware in place of Stim-sampled shots, decoding them with the same configurations (Sec.~\ref{sec:method}).

\section{Experimental Methodology}
\label{sec:method}

\begin{table}[t]
  \centering
  \small
  \caption{The nine evaluated codes span three families and distances from 3 to 18; all circuits run $d$ rounds of Z-basis memory, and two distance-3 codes also have syndrome data measured on hardware.}
  \label{tab:codes}
  \vspace{-3mm}
  \begin{tabular}{@{}lllcrrr@{}}
    \toprule
    Family & Code & Size ($d$) & Rounds & Detectors & Mechanisms & Hardware Data \\
    \midrule
    BB      & \bb{72}{12}{6}   & Small  & 6  & 432     & 16,164  & -- \\
            & \bb{144}{12}{12} & Medium & 12 & 1,728   & 67,752  & -- \\
            & \bb{288}{12}{18} & Large  & 18 & 5,184   & 206,352 & -- \\
    \midrule
    Surface & \bb{9}{1}{3}     & Small  & 3  & 24      & 219     & IQM \\
            & \bb{25}{1}{5}    & Medium & 5  & 120     & 1,677   & -- \\
            & \bb{49}{1}{7}    & Large  & 7  & 336     & 5,879   & -- \\
    \midrule
    Color   & \bb{7}{1}{3}     & Small  & 3  & 18      & 358     & Quantinuum \\
            & \bb{19}{1}{5}    & Medium & 5  & 90      & 2,959   & -- \\
            & \bb{37}{1}{7}    & Large  & 7  & 252     & 9,698   & -- \\
    \bottomrule
  \end{tabular}
  \vspace{-5mm}
\end{table}

\runin{Codes and Circuits.} We evaluate nine codes from three families (Table~\ref{tab:codes}). Circuits for these codes were obtained from~\cite{muller2025relay} for various noise levels and distances $d$. Every circuit runs $d$ rounds of Z-basis memory, and Stim derives its DEM. RQ1, RQ5, and RQ10 use all nine codes, RQ2--RQ4 and RQ6 use \bb{72}{12}{6}, the smallest BB code, and RQ7 uses the distance-3 surface code.

\runin{Noise Model.} For simulated shots, we use uniform circuit-level depolarizing noise at physical error rate $p$: a depolarizing channel of strength $p$ after every gate and on every data qubit before each round, and a bit flip with probability $p$ after every reset and before every measurement. We sweep $p$ from 0.002 to 0.004 for all decoders.

\runin{Hardware Syndrome Data.} We decode syndromes measured on two quantum computers. The first dataset comes from a 20-qubit IQM superconducting processor running a distance-3 rotated surface-code memory of logical $|0\rangle$ and $|1\rangle$ at 2, 4, 6, and 8 rounds, in three sessions over two consecutive days; each run has 20,000 shots, for a total of 480,000 shots. For each session, we build the DEM from that session's calibration snapshot: depolarizing errors derived from the randomized-benchmarking fidelity of every single-qubit gate and every two-qubit coupler, readout errors from every qubit's assignment errors, and idling errors from every qubit's $T_1$ and $T_2$. The second dataset comes from Quantinuum's H2 trapped-ion system. Bare-ancilla syndrome extraction is not fault-tolerant for the distance-3 color code, so we measure each weight-four stabilizer with an ancilla and a flag qubit~\cite{chao2018quantum}, all six stabilizers in every round, for three rounds of Z-basis memory on 13 qubits with 108 two-qubit gates and 36 detectors; we verified with Stim that this circuit has distance 3 with flags and 2 without. We ran 20,000 shots on the H2-1 system, and we build the DEM from H2's published average error rates ($1.15 \times 10^{-3}$ per two-qubit gate, $2.9 \times 10^{-5}$ per single-qubit gate, $1.47 \times 10^{-3}$ for state preparation and measurement, and $2.5 \times 10^{-4}$ memory error per qubit per layer). On both platforms, we count a shot as a logical error when the decoded observable flip differs from the measured one. Because the true hardware error is unknown at the exact time a shot is executed, these shots test the decoded observable rather than the full correction.

\begin{table}[t]
  \centering
  \small
  \caption{Each base decoder uses one configuration for both its standalone and its \sys runs, so that the two runs differ only in the priors of their members and never in the settings of the base decoder.}
  \label{tab:decoder-config}
  \vspace{-3mm}
  \begin{tabular}{@{}llr@{}}
    \toprule
    Decoder & Parameter & Value \\
    \midrule
    \bp     & Normalization $\alpha$ / iteration cap & 1.0 / 1,000 \\
    \midrule
    \relay  & Normalization $\alpha$ & 1.0 \\
            & Pre-leg memory strength $\gamma_0$ / budget & Tuned for each code / 80 \\
            & Relay legs $R$ / budget per leg & 300 / 60 \\
            & Converged legs to stop  & 1 or 5 \\
            & Relay-leg memory range [a,b] & Tuned for each code \\
    \midrule
    \gari   & Normalization $\alpha$ / iteration cap &   0.9922 / 400 \\
            & Members / schedule & 8 / Randomized serial-layered \\
    \midrule
    \osd    & Normalization $\alpha$ / BP iteration cap & 0.9 / 1000 \\
            & OSD method / order & Combination sweep / 7 \\
    \midrule
    \sys    & Members $K$ & 8 \\
            & Perturbation / size $\delta$ & Uniform additive / $0.0001-0.0022$ \\
    \bottomrule
  \end{tabular}
  \vspace{-5mm}
\end{table}

\runin{Perturbations and Randomness.}
To focus on the analysis of the effects of perturbation size $\delta$, we fix the directions $u^{(j)}$ across perturbation sizes, so two configurations that differ only in $\delta$ perturb every mechanism in the same direction but by a different amount. The effects of randomness in the sampling of  $u^{(j)}$ are removed by averaging over multiple random seeds in the evaluation. Finally, the members are nested in $K$, so an ensemble of $K' < K$ members consists of the first $K'$ members of the larger ensemble; consequently, a sweep over $K$ adds members rather than redrawing them. Note that when the base decoder has its own randomness, as \relay does in its memory strengths, all members share the same seed for it, so that members differ only in their priors, and not in memory strength or other parameters. By default, \sys runs with $K = 8$ members and uniform additive perturbations of size $\delta \approx p$ (Sec.~\ref{sec:design-sizing}); however, in some instances, $\delta$ is tuned to improve convergence. RQ7 and RQ10 vary the perturbation and $K$. 

\runin{Decoders Evaluated.} We pair each of four base decoders with its \sys version (Table~\ref{tab:decoder-config}): \bp and \bpsys, \relay and \relaysys, \gari and \garisys, and \osd and \osdsys. The \relay configuration is the reference configuration released with the \bb{144}{12}{12} data~\cite{muller2025relay}, and we run it with both stopping rules. Within each pair, the \sys members use the base decoder's configuration unchanged and share its random seeds, so that members differ only in their priors. \gari (we use the GARI-NMS variant) itself possesses an ensembling method, so we compare to both the ensemble and non-ensemble versions. For its own ensemble, we again use eight members. These members have randomized update schedules; the eight members of \garisys use a shared random schedule and assign different perturbed priors to each member. All decoders run in double precision, except in RQ6, which evaluates the effects of scaled-integer formats, which occur on specialized decoder hardware~\cite{maurer2025realtime}.

\runin{Metrics.} We report the logical error rate (LER) per round for simulated shots, which normalizes the failure rate per shot by the $d$ rounds of each circuit, and the LER per shot for hardware shots, where the number of rounds is allowed to vary. In both cases, we count a shot as a failure if the correction violates the syndrome or incorrectly predicts a flip of a logical observable, that is, if
\begin{equation}\label{eq:failure}
H\hat e \ne s \quad \text{or} \quad O\hat e \ne \ell,
\end{equation}
so that a decoder cannot hide non-convergence behind an arbitrary correction. We also count shots that fail to converge as failures, in keeping with a strict latency budget. The exception is \osd, which necessarily converges due to its post-processing. We measure latency in iterations of the base decoder. For a \sys ensemble, the ``parallel latency'' is the iteration count $T_{j^*}$ of the first returned member (Eq.~\ref{eq:select}), and we report the mean parallel latency as ``mean iterations''. We also report the distribution of parallel latencies across all shots in an experiment to assess \sys's effectiveness in reducing the tails of these distributions. Since Gaussian elimination is not a BP iteration, we report the latency of \osd as its BP iterations, with the understanding that shots reaching the iteration cap incur the additional runtime of OSD.

\runin{Collection Procedure and Software.} For each pair of circuit and configuration, we collect shots until we observe 650–1000 logical errors. The exception is [[288, 12, 18]], which uses only 2000 shots due to prohibitive simulation time. Shots are paired so that decoders see the same syndromes for each combination of code and error rate. We report Wilson confidence intervals on every LER. We use Stim 1.16.0, Sinter 1.16.0, ldpc 2.4.1, relay-bp 0.2.2, NumPy 2.5, and SciPy 1.18, batching shots across up to 4 HPE Cray XD220 CPU nodes, each with 64 cores.

\runin{Reproduction and use of AI.} Our open-source repository contains the decoder implementation, the simulated syndromes used for evaluation, and the data collected on both hardware platforms. We used Claude models (Fable 5.1 and Opus 5.5) and Grammarly AI to help write the analysis code and edit the text; the authors verified all results.

\section{Evaluation, Results, and Analysis}
\label{sec:eval}

We organize our evaluation around ten research questions. RQ1--RQ4 apply \sys to each base decoder in turn (\bp, \relay, \gari, and \osd), RQ5 and RQ6 test it under iteration limits and at reduced precision, RQ7 and RQ10 ablate the perturbation and the number of members, and RQ8 and RQ9 decode syndromes measured on IQM and Quantinuum hardware. In every figure, each base decoder is drawn in light, dashed, with hollow markers, and its \sys version follows, drawn in dark, solid, with filled markers.

\subsection{RQ1: Does \sys Make BP Faster and More Accurate?}\label{sec:rq1}

\begin{figure}[t]
  \centering
  \includegraphics[width=0.95\linewidth]{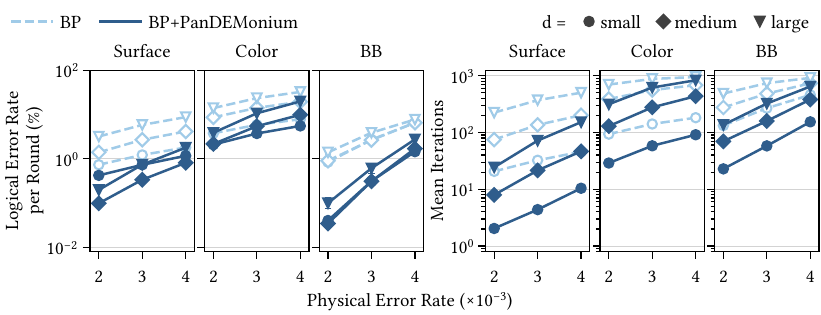}
  \vspace{-4mm}
  \caption{\bpsys lowers both the LER and the mean iterations of \bp on all nine codes, by up to $26\times$ and $10\times$, with the largest gains on the BB codes and the larger surface codes at low physical error rates (small, medium, and large codes have distance 3, 5, and 7 for surface and color, and 6, 12, and 18 for BB).}
  \label{fig:rq1}
  \vspace{-5mm}
\end{figure}

We first apply \sys to the simplest base decoder, plain min-sum BP, on all nine codes at physical error rates from 0.002 to 0.004 (Fig.~\ref{fig:rq1}). As expected, \bp alone struggles under circuit-level noise: averaged over the 27 points, its LER is \averageLerBp{} per round, and on the larger color codes, its mean iteration count approaches the 1,000-iteration cap (e.g., 875 iterations on the distance-7 color code at $p = 0.003$), which indicates that it never converges on most of their shots. \bpsys rescues many of these shots, because a shot fails only when every member fails, and a perturbed member often escapes the trapping set that holds the others. As a result, \bpsys lowers the average LER to \averageLerBpEns{} per round and reduces the mean iterations by \iterReductionBpAllcodes{} on average, with no point at which it is slower or less accurate than \bp.

The size of the gain depends heavily on the code. The BB codes and the distance-5 and distance-7 surface codes benefit the most, with LERs reduced by $2.8$--$26\times$; for instance, on the \bb{144}{12}{12} code at $p = 0.002$, \bpsys reduces the LER from 0.9\% to 0.03\% per round. In contrast, the distance-3 surface and color codes gain only $1.4$--$1.8\times$, because \bp already converges on most of their shots and leaves few hard syndromes for the members to rescue. The mean iterations drop by up to $10\times$ (from 20.6 to 2.0 iterations on the distance-3 surface code and from 223 to 24.3 on the distance-7 surface code, both at $p = 0.002$). Interestingly, both gains shrink as $p$ grows: on \bb{72}{12}{6}, the LER improves by $21\times$ at $p = 0.002$ but by $4.5\times$ at $p = 0.004$. This is likely because a higher error rate produces more syndromes that are hard for every member at once, so the members increasingly fail together.

\begin{observation}
\sys makes plain BP both faster and more accurate on every code, lowering its average LER from \averageLerBp{} to \averageLerBpEns{} per round and its mean iterations by \iterReductionBpAllcodes{}, with gains of up to $26\times$ on BB codes. As an implication, decoder designers can obtain a substantially better BP decoder for quantum LDPC codes by spending parallel rather than sequential work, without changing the decoder itself.
\end{observation}

\begin{figure}[t]
  \centering
  \includegraphics[width=0.95\linewidth]{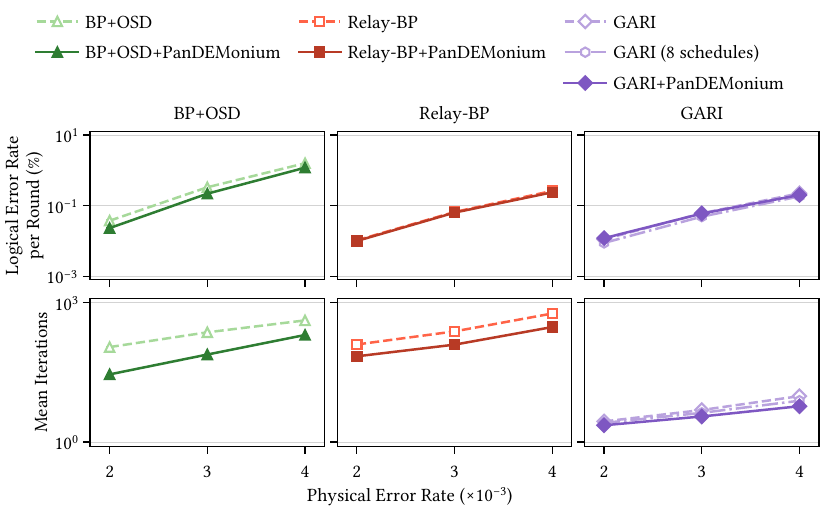}
  \vspace{-4mm}
  \caption{On \bb{72}{12}{6}, \sys reduces the mean iterations of \relay by $1.8$--$2.0\times$, of \gari's own eight-member ensemble by 11--24\%, and of the BP stage of \osd by \iterReductionBposd{}, at an equal or similar LER, which shows that perturbed priors compose with post-processing, memory, and graph augmentation}
  \label{fig:rq234}
  \vspace{-5mm}
\end{figure}

\begin{figure}[t]
  \centering
  \includegraphics[width=0.95\linewidth]{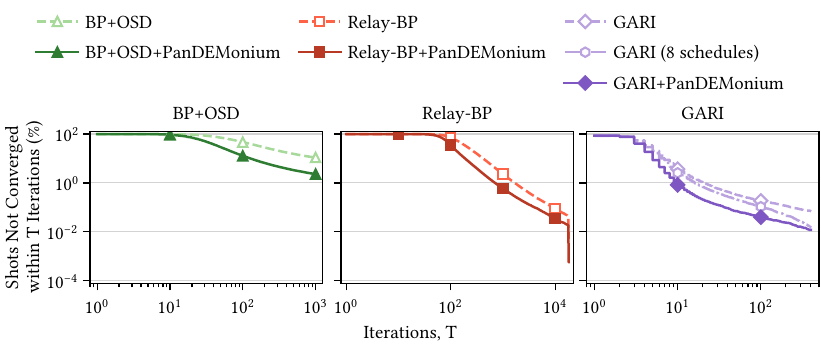}
  \vspace{-4mm}
  \caption{On \bb{72}{12}{6} at $p = 0.003$, \sys also shrinks the tail of the iteration count: the share of shots that \osd never decodes within 1,000 iterations falls from 10.9\% to 2.3\%. We also observe a substantial reduction in high-iteration-count syndromes when used with \relay and \gari.}
  \label{fig:tail}
  \vspace{-5mm}
\end{figure}

\subsection{RQ2: Does \sys Compose with Post-Processing?}\label{sec:rq2}

\osd is accurate, but whenever its BP stage fails, it runs that stage to its iteration cap and then performs cubic-time elimination (Sec.~\ref{sec:bg-bp}). Because \osdsys returns as soon as any member's BP stage converges, it avoids both on every shot that at least one member decodes by BP alone (Fig.~\ref{fig:rq234}). We find that \sys substantially reduced the number of OSD calls; on [[72,12,6]] at $p=0.003$, the number of calls drops from 10.9\% of shots to only 2.3\%, indicating that \osdsys invokes elimination considerably less often. \osdsys also lowers the LER at every $p$, from \averageLerBposd{} to \averageLerBposdEns{} per round on average. Remarkably, \bpsys without any post-processing matches or beats \osd on this code (Fig.~\ref{fig:rq1}): its LER is 0.040\% versus 0.037\% per round at $p = 0.002$, 0.31\% versus 0.33\% at  $p = 0.003$, and 1.4\% versus 1.6\% at $p = 0.004$, with fewer iterations and no post-processing.

\begin{observation}
\osdsys reduces the BP iterations of \osd by \iterReductionBposd{} while lowering its LER. Parallel perturbation and post-processing are complementary: \sys resolves most hard syndromes in parallel and leaves cubic-time elimination as a rare fallback for the few syndromes that no member decodes by BP.
\end{observation}

\subsection{RQ3: Does \sys Improve \relay?}\label{sec:rq3}

\relay already reaches high accuracy, but it does so by chaining legs in sequence (Sec.~\ref{sec:bg-relay}), and its stopping rule sets how long the chain runs. Stopping after the first found solution is fast, whereas collecting multiple solutions and returning the one with the lowest weight can improve accuracy at the cost of speed. We therefore evaluate \relay and \relaysys with both stopping rules on \bb{72}{12}{6} (Fig.~\ref{fig:rq234} shows the five-solution rule). Our analysis reveals that \relaysys reduces the mean number of iterations for \relay under both rules. When \relay stops after one solution, the reduction grows with $p$, from $2.1\times$ at $p = 0.002$ to $4.6\times$ at $p = 0.004$ (from 101 to 22 iterations), for 65\% fewer iterations on average. This is because hard syndromes need more legs before their first converged leg at higher error rates, and every leg that the fastest member saves shortens the race. When \relay stops after five solutions, \relaysys needs $1.8$--$2.0\times$ fewer iterations, or 47\% fewer on average; the gain is likely smaller because each member must still run the legs that collect its later solutions after its first one. Importantly, the LER of \relaysys is equal to or lower than that of \relay at every $p$ under both rules (e.g., 0.25\% versus 0.27\% per round at $p = 0.004$ with five solutions), so the speedup comes at no cost in accuracy. The tail shrinks as well (Fig.~\ref{fig:tail}): at $p = 0.003$, 2.3\% of shots require more than 1,000 iterations under \relay, but 0.6\% under \relaysys.

\begin{observation}
\relaysys reduces the mean iterations of \relay by 47--65\% on average and by up to $4.6\times$, at an equal or lower LER. As a consequence, even the most accurate BP decoder leaves a parallel speedup unused, and real-time decoders built on \relay should allocate spare parallel units to perturbed copies of it.
\end{observation}

\subsection{RQ4: Does \sys Improve an Already Parallel Ensemble?}\label{sec:rq4}

\gari is another BP-family decoder that races members in parallel (Sec.~\ref{sec:bg-gari}), so we now test whether \sys still helps when the base decoder has its own source of parallel diversity. We compare \gari's own ensemble of eight members, which differ in their randomized update schedules, with \garisys, whose eight members keep their schedules consistent across members, and instead receive their own perturbed priors. Averaged over the eight physical error rates from 0.002 to 0.009 on \bb{72}{12}{6} (Fig.~\ref{fig:rq234} shows the three lowest), \garisys needs \iterReductionGariEight{} fewer mean iterations than \gari's ensemble, by 11\% at $p = 0.002$ and 24\% at $p = 0.004$, at a similar LER (\averageLerGariEightEns{} versus \averageLerGariEight{} per round on average; identical at $p \ge 0.006$ but $1.1$--$1.4\times$ higher at $p \le 0.004$, where the first-valid rule returns a fast member's less likely correction). Compared with a single \gari decoder, \garisys needs \iterReductionGariOne{} fewer iterations and lowers the LER from \averageLerGariOne{} to \averageLerGariOneEns{} per round. Note that the absolute saving grows with $p$, because the mean iterations of \gari rise from about 3 at $p = 0.002$ to more than 200 at $p = 0.009$. The relative gain is smaller than for \bp and \relay, likely because \gari's rewired graph already removes many of the short cycles that trap plain BP, and its randomized schedules diversify its members, leaving fewer hard syndromes for the perturbed priors to rescue.

\begin{observation}
\sys makes even an already parallel ensemble faster at a similar accuracy, reducing the iterations of \gari by \iterReductionGariEight{}. Perturbed priors complement other sources of diversity and can be adopted by parallel decoders such as \gari by loading one prior vector per member, without adding any additional parallel units.
\end{observation}

\subsection{RQ5: Which Decoder Is Most Accurate Within an Iteration Limit?}\label{sec:rq5}

\begin{figure}[t]
  \centering
  \includegraphics[width=0.99\linewidth]{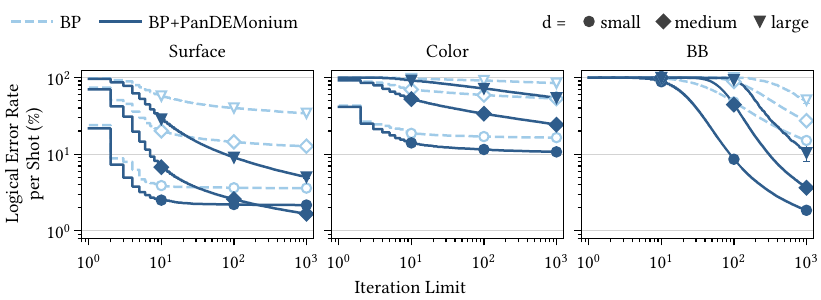}
  \vspace{-3mm}
  \caption{Within every iteration limit, \bpsys reaches a lower LER than \bp, and on the surface codes it surpasses the accuracy that \bp reaches within 1,000 iterations using only 10 iterations.}
  \label{fig:rq5}
  \vspace{-3mm}
\end{figure}

A real-time decoder must answer within a fixed budget, so the question that sets provisioning is not just which decoder is most accurate, but which decoder is most accurate within a given iteration limit. We therefore sweep the iteration limit $D$ at $p = 0.003$ and count every shot that exceeds it as a failure (Fig.~\ref{fig:rq5}). As expected, \bpsys achieves a lower LER than \bp for all limits and all codes. More importantly, it requires a much smaller limit to achieve a given accuracy. On the surface codes, \bpsys with a limit of only 10 iterations is already more accurate than \bp with 1,000 iterations, a $100\times$ smaller budget. On the color codes and on \bb{72}{12}{6}, \bpsys with 100 iterations is more accurate than \bp with 1,000 (e.g., 8.6\% versus 15.1\% per shot on \bb{72}{12}{6}). For the two larger BB codes, both decoders exceed the 10-iteration limit on nearly every shot, and the advantage of \bpsys emerges after about 100 iterations, reaching a $4.9$--$7.5\times$ lower LER at 1,000 iterations. 

\sys also shortens the latency tail of all three decoders (Fig.~\ref{fig:tail}). For BP+OSD, BP fails to converge within its budget of 1,000 iterations on 10.9\% of shots, each of which must then be passed to the much costlier OSD stage; with \sys, this falls to 2.3\%, $4.8\times$ fewer. For \relay, the fraction of shots still running after 1,000 iterations falls from 2.3\% to 0.60\% ($3.8\times$), and the 99th-percentile latency from 1,684 to 708 iterations ($2.4\times$). For non-parallel \gari, the fraction of shots unconverged after 10 falls from 3.7\% to 0.84\% ($4.4\times$), compared with 2.6\% for \gari's own ensemble of eight randomized schedules, and after 100 sweeps from 0.19\% to 0.04\%, compared with 0.11\%. Again, reducing these tail latencies prevents blocking of error correction cycles. 

\begin{observation}
Under a fixed iteration limit, \bpsys outperforms \bp on every code and matches its accuracy with a $10$--$100\times$ smaller limit on the surface and color codes. \sys is also particularly effective at reducing latency for difficult syndromes.
\end{observation}

\subsection{RQ6: Does \sys Retain Its Gains at Reduced Numerical Precision?}\label{sec:rq6}

\begin{figure}[t]
  \centering
  \includegraphics[width=0.99\linewidth]{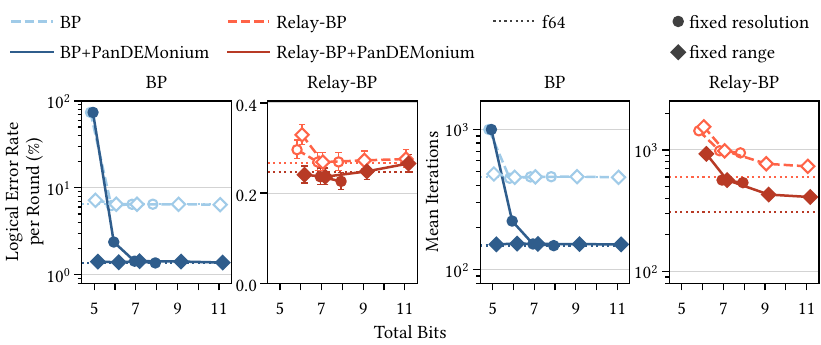}
  \vspace{-4mm}
  \caption{\sys keeps its gains at every integer width whose range holds the LLRs: with a fixed range, \bpsys needs $3.0\times$ fewer iterations than \bp down to 5 bits and \relaysys $1.7$--$1.8\times$ fewer than \relay down to 6 bits, at a LER within the confidence intervals of double precision (f64), whereas with a fixed resolution a 5-bit range saturates the LLRs and \bp itself fails.}
  \label{fig:rq6}
  \vspace{-5mm}
\end{figure}

Hardware decoders replace floating point with narrow integers to save area, and Maurer et al.\ found that 4- to 6-bit scaled integers suffice for \relay~\cite{maurer2025realtime}. Reduced precision poses a specific risk for \sys: once the prior LLRs are quantized, any perturbation smaller than one quantization step rounds away, and members with different priors become identical. We evaluate \bp and \relay and their \sys versions on \bb{72}{12}{6} at $p = 0.004$ with scaled-integer formats from 5 to 11 total bits, under two quantization schemes, one that fixes the resolution of the LLRs and one that fixes their range (Fig.~\ref{fig:rq6}). With a fixed range, \bpsys needs $3.0\times$ fewer iterations than \bp (155 versus 466--492) at every width down to 5 bits, \relaysys needs $1.7$--$1.8\times$ fewer than \relay down to 6 bits, and the LERs of both stay within the confidence intervals of double precision. With a fixed resolution, the iterations of both base decoders rise sharply below 7 bits, and at 5 bits, \bp and \bpsys alike reach the cap on three-quarters of the shots because the narrow range saturates the LLRs that BP relies on to converge. These results indicate that \sys composes with the integer formats of hardware decoders, provided that each perturbation exceeds one quantization step.

\begin{observation}
\sys retains its speedup at the integer precisions used by hardware decoders, down to 5 bits for \bp and 6 bits for \relay. As an implication, a quantized implementation of \sys should size up its perturbation relative to the quantization step, so that every member's priors remain distinct after rounding at every width.
\end{observation}

\subsection{RQ7: How Should the Priors Be Perturbed?}\label{sec:rq7}

\begin{figure}[t]
  \centering
  \includegraphics[width=0.95\linewidth]{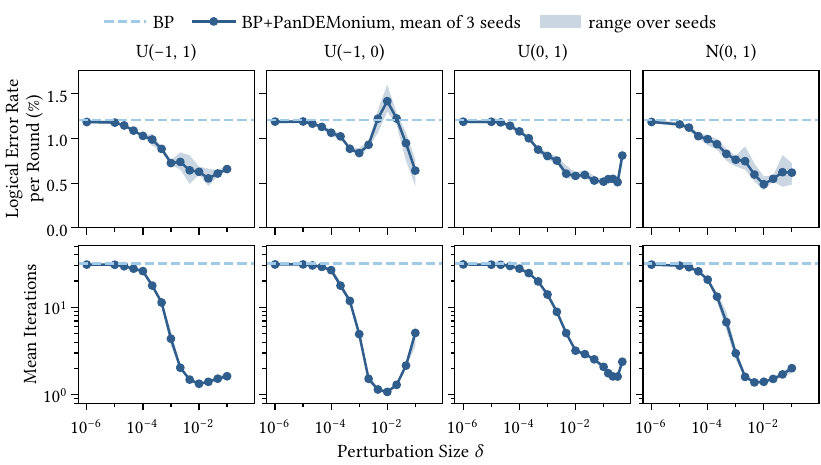}
  \vspace{-4mm}
  \caption{The perturbation size has a larger effect than its distribution: at its best size, every scheme halves the LER of \bp and cuts its mean iterations by $18$--$28\times$, and the two zero-mean schemes, U($-1$, 1) and N(0, 1), keep their gains over the widest range of perturbation sizes.}
  \label{fig:rq7}
  \vspace{-5mm}
\end{figure}

\sys can draw its directions from any distribution and apply them additively (Sec.~\ref{sec:design-sizing}). We ablate four perturbation schemes, namely uniform additive of three range types ((-1, 1), (-1, 0), and (0, 1)) and Gaussian additive on mean and standard deviation of 0 and 1, respectively, on the distance-3 surface code (Fig.~\ref{fig:rq7}). Every scheme shows the trade-off that we anticipated in Sec.~\ref{sec:design-sizing}: below $\delta = 10^{-4}$ the members are nearly identical and recover the base decoder (1.2\% per round and 31 iterations), whereas at its best size every scheme reaches a similar optimum, a LER of 0.51--0.58\% per round and 1.1--1.7 mean iterations. The schemes differ in how wide that optimum is: the one-sided U($-1$, 0) collapses in the middle of the sweep, where it raises the LER to 1.4\%, above \bp itself, because a purely negative shift drives the small priors to the clip value and removes their mechanisms; the one-sided U(0, 1) needs a $10\times$ larger $\delta$ and degrades beyond $\delta = 0.3$; and the zero-mean U($-1$, 1) and N(0, 1) stay within $1.3\times$ of their best over two decades of $\delta$. Since the Gaussian offers no substantial advantage over the uniform within the spread over seeds, \sys uses uniform additive perturbations by default for its simplicity.

\begin{observation}
The perturbation size has a larger effect than its distribution: most schemes reach a similar optimum, and zero-mean perturbations keep it over the widest range of sizes. Practitioners should tune one parameter, the ratio of the perturbation size to the physical error rate, and can generally keep the simplest zero-mean uniform scheme.
\end{observation}

\subsection{RQ8 and RQ9: Does \sys Help on Syndromes from Real Hardware?}\label{sec:rq8}\label{sec:rq9}

\begin{figure}[t]
  \centering
  \includegraphics[width=0.99\linewidth]{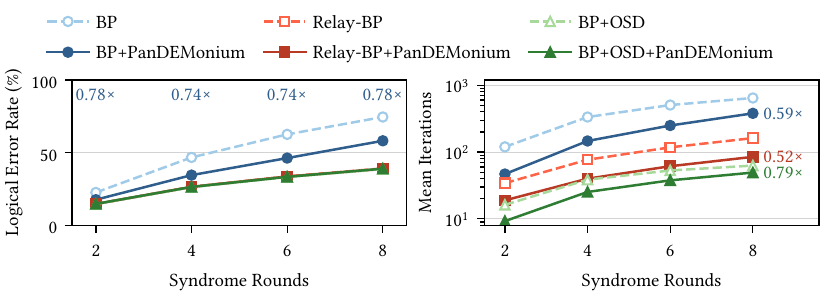}
  \vspace{-4mm}
  \caption{On IQM surface-code syndromes, \sys lowers the LER of \bp by 22--26\% at every depth and roughly halves the mean latency of every base decoder, without raising the LER of \relay or \osd (three sessions and both memory states, 120,000 shots per point). The mean latency of \bp is dominated by shots that never converge and run to its 1,000-iteration cap.}
  \label{fig:rq8}
  \vspace{-5mm}
\end{figure}

Simulated noise matches the decoder's DEM by construction, whereas hardware noise does not: real devices exhibit non-uniform, drifting, and correlated errors that a calibrated DEM can only approximate. We therefore decode the IQM surface-code syndromes (RQ8) and the Quantinuum color-code syndromes (RQ9) with \bp, \relay, and \osd and their \sys versions, using the same decoder settings as in simulation (Sec.~\ref{sec:method}), so that any difference from simulation stems from the data rather than from the decoders, and we pool every result over all runs of a platform unless stated otherwise, so that every comparison rests on at least 20,000 shots.

\runin{IQM Surface Code (RQ8).} As expected from simulation, \sys helps plain BP the most, because BP fails to converge on many hardware syndromes and a perturbed member often converges where the others do not (Fig.~\ref{fig:rq8}). \bpsys lowers the LER of \bp by 22--26\% at every depth, from 22.6\% to 17.6\% at two rounds and from 74.6\% to 58.2\% at eight rounds, and it does so in all 24 runs, across all three sessions and both memory states (per-run ratios of $0.71$--$0.83\times$). At the same time, it reduces the mean latency of \bp by $1.7$--$2.6\times$. Interestingly, \relaysys and \osdsys leave the LER of their base decoders unchanged (per-run ratios of $0.99$--$1.02\times$) but are substantially faster: \relaysys halves the mean latency of \relay at every depth ($0.52$--$0.54\times$), and \osdsys reduces the mean latency of \osd by $1.3$--$1.8\times$. Note that the mean latency of \bp is set almost entirely by the shots on which it never converges: each of them runs to the 1,000-iteration cap, and together they account for 97--98\% of all its iterations, whereas the shots that \bp does converge on need only 4.5--37 iterations on average. The same holds for the 80-iteration BP stage of \osd. \relay, in contrast, converges on every shot, because each new leg escapes the oscillation that traps BP, so its latency is never set by a cap.

\begin{observation}
On surface-code syndromes from superconducting hardware, \sys lowers the LER of \bp by 22--26\% in all 24 runs and makes \relay and \osd $1.3$--$1.9\times$ faster at an unchanged LER. Thus, the gains of \sys survive the mismatch between a calibration-derived DEM and real-device noise, and they hold across sessions on different days, across both memory states, and across circuit depths.
\end{observation}

\begin{figure}[t]
  \centering
  \includegraphics[width=0.95\linewidth]{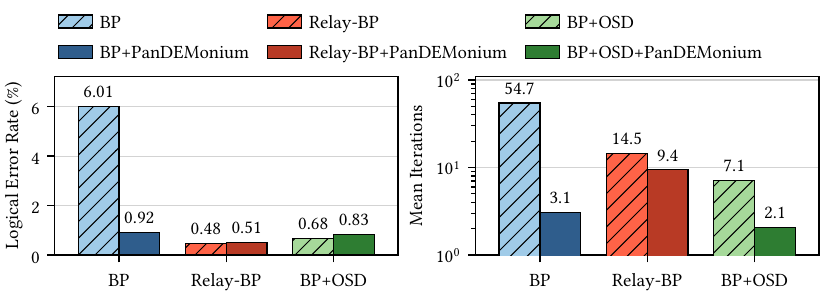}
  \vspace{-4mm}
  \caption{On color-code syndromes from Quantinuum's H2-1 trapped-ion system, \sys lowers the LER of \bp by $6.5\times$ and its mean latency by $18\times$ and makes \relay $1.5\times$ faster at similar LER.}
  \label{fig:rq9}
  \vspace{-5mm}
\end{figure}

\runin{Quantinuum Color Code (RQ9).} The color code tells the same story for \bp and \relay, but more strongly (Fig.~\ref{fig:rq9}). The H2-1 syndromes are noisier than H2's published error rates predict: detection events occur $2.3\times$ as often as under the DEM, and 78\% of the excess comes from a single stabilizer and its flag, so every decoder works with a mismatched model. Without decoding, 2.69\% of the shots flip the logical observable, and plain \bp does worse than that (6.01\%): it fails to converge on 5.1\% of the shots, which account for 84\% of its logical errors. Because a perturbed member almost always converges (the ensemble fails to converge on only 0.07\% of the shots), \bpsys lowers the LER of \bp by $6.5\times$, to 0.92\%, and cuts its mean latency by $18\times$, from 54.7 to 3.1 iterations; as on IQM, the mean of \bp is dominated by its non-converged shots, which make up 92\% of its iterations, while its converged shots need only 4.3 iterations on average. \relaysys matches the LER of \relay (0.51\% versus 0.48\%) while reducing its mean latency by $1.5\times$, from 14.5 to 9.4 iterations. For reference, the lookup-table decoder that stores the most likely explanation for every one- and two-fault syndrome that Quantinuum uses for this code reaches 0.47\%. In contrast, \osdsys reduces the mean latency of \osd by $3.4\times$ but slightly increases its LER from 0.68\% to 0.83\%. This is because every \osd member returns a valid correction, so the first-valid rule selects whichever member's BP stage converges first, which is sometimes a less likely correction than the one OSD would have found after BP alone failed. A ten times smaller perturbation does not remove this effect, which confirms that it stems from the selection rule rather than from distorted priors.

\begin{observation}
On color-code syndromes from trapped-ion hardware, whose detection events occur $2.3\times$ as often as its published error rates predict, \sys lowers the LER of \bp by $6.5\times$ and makes \relay $1.5\times$ faster at the same LER, and it trades a slightly higher LER of \osd for $3.4\times$ fewer iterations.
\end{observation}

\subsection{RQ10: How Many Members Does \sys Need?}\label{sec:rq10}

\begin{figure}[t]
  \centering
  \includegraphics[width=\linewidth]{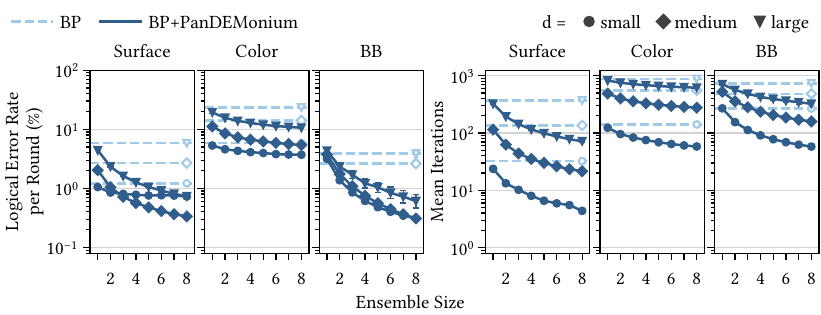}
  \vspace{-8mm}
  \caption{Four members capture 81--90\% of the LER reduction of eight members, and the BB codes, whose hard syndromes offer more room for diversity, keep improving up to eight members.}
  \label{fig:rq10}
  \vspace{-2mm}
\end{figure}

The number of members $K$ sets both the gain and the cost of \sys, since each member needs one parallel unit and adds up to one decoder's worth of work. Because members are nested (Sec.~\ref{sec:design-construct}), each ensemble in our sweep extends the previous one rather than redrawing it, and we evaluate \bpsys with $K = 1$ to 8 members on all nine codes at $p = 0.003$ (Fig.~\ref{fig:rq10}). We observe clear diminishing returns: four members already capture 81--90\% of the reduction in LER that eight members achieve over \bp, and 74--88\% of the reduction in mean iterations. Notably, the larger codes saturate later: two members capture 75\% of the eight-member gain on the distance-3 surface code but only 38--47\% on the two larger BB codes, and the LER of the BB codes still falls between seven and eight members. Interestingly, a single perturbed member is already more accurate than \bp on the surface and color codes (e.g., 4.7\% versus 6.1\% per round on the distance-7 surface code) but less accurate on the BB codes (e.g., 3.3\% versus 2.8\% per round on \bb{72}{12}{6}), whereas two members outperform \bp on every code. Hence, on the BB codes, the gain of \sys stems from the race between members rather than from the perturbation itself.

\begin{observation}
A small ensemble of four members captures most of the gain of \sys, and larger codes benefit from more members. Broadly, the number of parallel units should scale with code size, and modest hardware with four to eight parallel units already improves decoding for codes that near-term devices run.
\end{observation}

\section{Related Work and Discussion}
\label{sec:related_work}

\begin{table}[t]
  \centering
  \small
  \caption{Accurate BP-family decoders add serial post-processing or run many BP passes in sequence; only \gari, BP-SF, and \sys race BP decoders in parallel.}
  \label{tab:bp-family}
  \vspace{-3mm}
  \begin{tabular}{@{}lll@{}}
  \toprule
  Decoder & Key Idea & Latency Set By \\
  \midrule
  \osd~\cite{panteleev2021degenerate} & Elimination on ranked columns & Iterations + elimination \\
  BP-LSD~\cite{hillmann2025localized} & Elimination on local clusters & Iterations + cluster solve \\
  BPGD~\cite{yao2024belief} & Fix reliable variables, rerun BP & Sequential BP runs \\
  \relay~\cite{muller2025relay} & Chain disordered-memory legs & Sequential BP runs\\
  PriorTilt~\cite{ye2026priortilt} & Readjust sparse priors within one BP run & Sequential BP runs \\
  qDither~\cite{cai2026ditheredbeliefpropagationrealtime} & Chain attempts on randomly blended priors & Sequential BP runs \\
  TCBP-JOBS~\cite{howe2026tcbpjobsgpuacceleratedquantumerror} & Parallel OSD searches on jittered orders & BP + neural network \\ & & + OSD search  \\
  BP-SF~\cite{wang2026BPSF} & Parallel BP on flipped syndromes & Initial BP run \\ & & + first valid member \\
  GARI~\cite{maan2026decoding} & Rewire DEM, race schedules & First valid member \\
  \textbf{\sys (this work)} & \textbf{Race copies on perturbed priors} & \textbf{First valid member} \\
  \bottomrule
\end{tabular}
  \vspace{-3mm}
\end{table}

\runin{Improving BP for Quantum Codes.} Poulin and Chung~\cite{poulin2008iterative} identified degeneracy and short cycles as the main obstacles to BP on quantum codes and proposed retrying a failed decode with randomly perturbed priors, one retry after another; Wang et al.~\cite{wang2012enhanced} refined this idea with feedback-based prior adjustment. Panteleev and Kalachev~\cite{panteleev2021degenerate} introduced \osd, and Roffe et al.~\cite{roffe2020decoding} showed that it performs well across quantum LDPC codes; later work shortened its cubic-time post-processing with localized clusters~\cite{hillmann2025localized}, ambiguity clustering~\cite{wolanski2024ambiguity}, and ordered Tanner forests~\cite{iolius2026almost}. Other work modifies BP itself, through guided decimation~\cite{yao2024belief}, stabilizer inactivation~\cite{ducrest2022stabilizer}, generalized BP~\cite{old2023generalized}, memory terms~\cite{kuo2022exploiting}, and the disordered, relayed memory of \relay~\cite{muller2025relay}. As Table~\ref{tab:bp-family} shows, the most accurate of these decoders spend their extra work in sequence. \sys is complementary to all of them: it changes none of their updates and instead runs perturbed copies of each in parallel. In concurrent work, Ye and Delfosse~\cite{ye2026priortilt} modify a sparse, adaptively chosen subset of BP priors within one sequential decode. After some initial ordinary BP iterations, PriorTilt shifts the priors of the few nodes. During decoding, it periodically recomputes these shifts, stopping at the first valid correction. In another concurrent work, Cai et al.~\cite{cai2026ditheredbeliefpropagationrealtime} proposed dithered BP (qDither). When a standard min-sum attempt fails, qDither chains further BP attempts, each starting from priors that blend with the previous attempt's posteriors. It returns the first valid correction, or the lowest-weight of several. Both PriorTilt and qDither perturb priors, similar to \sys, however this perturbation happens sequentially, while \sys fixes each member's priors offline and runs the members in parallel. In principle, either a PriorTilt or a qDither decoder could serve as a \sys{} ensemble member.

\runin{Ensemble Decoding.} Classical coding theory has long used decoder ensembles, such as BP over multiple parity-check matrices~\cite{hehn2010multiple} or over code automorphisms~\cite{geiselhart2021automorphism}, and automorphism ensembles were recently carried to quantum LDPC codes~\cite{koutsioumpas2025automorphism}. Shutty et al.~\cite{shutty2024efficient} ensembled matching decoders for the surface code. Like \sys, this method draws diversity from perturbed priors, but it targets
accuracy rather than latency, waits for every member before pooling, and relies on matching, which does not apply directly to BB codes. Jones~\cite{jones2024improvedaccuracydecodingsurface} proposed matching synthesis, which combines the
corrections of several approximate matching decoders. Similar to~\cite{shutty2024efficient}, it is built on matching, which prevents it from being applied directly to BB codes. Wang et al.~\cite{wang2026BPSF} proposed BP-SF, which first runs BP and, if it fails, selects the bits that oscillated most during that run, flips small combinations of them, and decodes each resulting syndrome with an independent BP trial in parallel, returning the first valid correction. BP-SF shares \sys's first-valid selection but perturbs the syndrome rather than the priors, and its trials begin only after the initial BP attempt fails, whereas \sys's members all start when the syndrome arrives.
Maan et al.~\cite{maan2026decoding} proposed \gari, which rewires the DEM to remove the short cycles caused by correlated errors and then races min-sum decoders with randomized update schedules, stopping at the first that converges (Sec.~\ref{sec:bg-gari}). \sys differs in its sources of diversity and generality: it perturbs the priors rather than the schedule, leaves the DEM unchanged, and applies to any BP-family decoder, including \relay, \osd, and \gari itself, where the two sources of diversity combine. In concurrent work, Howe et al.~\cite{howe2026tcbpjobsgpuacceleratedquantumerror} calibrate fault probabilities from BP trajectories with a small neural network and, on shots where BP fails, run OSD followed by beam search over column orderings, jittered with Gumbel noise, in parallel on a GPU. TCBP-JOBS thus perturbs OSD's column ordering rather than BP's priors.

\runin{Hardware Realizations.} Real-time decoders are ultimately realized in hardware. Maurer et al.~\cite{maurer2025realtime} implemented \relay on an FPGA with 4- to 6-bit integer arithmetic, B\'ascones et al.~\cite{bascones2026scalable} implemented GARI's parallel ensemble on an FPGA, and architecture work has designed fast approximate decoders for the surface code~\cite{holmes2020nisq,das2022afs}. \sys maps naturally onto such platforms, since its members share no state until selection: an FPGA or ASIC can instantiate $K$ BP cores side by side, and a GPU can run members as independent batches. Our evaluation establishes the relative performance of \sys against its base decoders, which is why we measure latency in BP iterations, a metric that carries over to any implementation with a fixed cost per iteration. Our results on reduced precision indicate that this relative advantage persists across the integer formats used by hardware decoders.


\runin{Why \sys Is Different.} \sys rests on one simple observation: BP's sensitivity to its initialization, usually seen as a weakness, can serve as a source of parallelism. This observation yields a technique with three properties that no prior decoder combines. First, \sys is decoder-agnostic: it wraps plain BP or any variant of it without changing a line of their code, and it improves each, including the parallel ensemble of \gari. Second, \sys improves latency and accuracy simultaneously because the hard syndromes that drive the latency tail also cause most logical errors, and a race over perturbed members rescues them. Third, \sys is embarrassingly parallel and deterministic, so it converts spare parallel hardware directly into a shorter tail. Remarkably, this simplicity is enough for plain BP to match or outperform \osd on \bb{72}{12}{6} without any post-processing, and the gains carry over to syndromes measured on IQM and Quantinuum hardware. \emph{Our work thus shows that the parallel race, rather than ever more elaborate sequential decoders, offers a simple and general path to fast and accurate real-time decoding.}

\section{Conclusion}
\label{sec:conclusion}

This work presented \sys, a decoder-agnostic technique that makes any BP-family decoder embarrassingly parallel by racing copies of it on perturbed DEM priors and returning the first valid correction. Across nine BB, surface, and color codes, \sys lowered the logical error rate of plain BP from \averageLerBp{} to \averageLerBpEns{} per round and its mean iterations by \iterReductionBpAllcodes{}, enough to match \osd on \bb{72}{12}{6} without post-processing. It also reduced the iterations of \relay, \gari, and \osd at similar logical error rate, including \gari's own parallel ensemble, reached BP's accuracy within $10$--$100\times$ smaller iteration limits, retained its gains down to 5-bit integer arithmetic, and improved decoding of syndromes measured on IQM and Quantinuum hardware. Our ablations showed that the perturbation size must scale with the physical error rate and that four members capture most of the gain. In summary, our findings suggest reevaluating how resources are allocated for real-time, BP-based decoders: rather than only increasing decoder complexity with additional sequential processing, designers should utilize compute resources to create perturbed copies of the decoder for ensembling. 

\section*{Acknowledgments}

This work was performed at Rice University and the Oak Ridge National Laboratory. It was supported by the Ken Kennedy Institute and the Smalley-Curl Institute at Rice University. It was supported by the U.S. Department of Energy, Office of Science, National Quantum Information Science Research Centers, Quantum Science Center. This manuscript has been authored in part by UT-Battelle, LLC under Contract No. DE-AC05-00OR22725 with the U.S. Department of Energy. The United States Government retains, and the publisher, by accepting the article for publication, acknowledges that the United States Government retains a non-exclusive, paid-up, irrevocable, worldwide license to publish or reproduce the published form of this manuscript, or allow others to do so, for United States Government purposes. The Department of Energy will provide public access to these results of federally sponsored research in accordance with the DOE Public Access Plan (http://energy.gov/downloads/doe-public-access-plan).

\balance

\bibliographystyle{plain}
\bibliography{main}

@article{cai2026ditheredbeliefpropagationrealtime,
      title={Dithered Belief Propagation for Real-Time Quantum Memory Decoding}, 
      author={Zhengyu Cai and Mohamad Ali Jarkas and Bokun Zhao and Warren J. Gross},
      year={2026},
      journal={arXiv preprint arXiv:2611.07144}, 
}

@article{howe2026tcbpjobsgpuacceleratedquantumerror,
      title={{TCBP-JOBS}: {GPU}-Accelerated Quantum Error Correction Decoding and Noise Learning with Near-Optimal Accuracy}, 
      author={Ben Howe and Satvik Maurya and Jan Olle and Ivan Basov and Muyuan Li and Justin G. Lietz and Kevin Young and Krysta M. Svore},
      year={2026},
      journal={arXiv preprint arXiv:2611.21321}, 
}

@INPROCEEDINGS{wang2026BPSF,
  author={Wang, Ming and Li, Ang and Mueller, Frank},
  booktitle={2026 IEEE International Symposium on High Performance Computer Architecture (HPCA)}, 
  title={Fully Parallelized BP Decoding for Quantum {LDPC} Codes Can Outperform {BP-OSD}}, 
  year={2026},
  volume={},
  number={},
  pages={1-14},
  doi={10.1109/HPCA68181.2026.11408621}}

@article{bhattacharyya2026highlyaccuratefastdecoding,
      title={A Highly Accurate Fast Decoding Framework for {QLDPC} codes Accelerated by Noise Perturbation and Ensemble Decoding}, 
      author={Mainak Bhattacharyya and Ankur Raina},
      year={2026},
      journal={arXiv preprint arXiv:2608.09583}, 
}

@article{jones2024improvedaccuracydecodingsurface,
      title={Improved accuracy for decoding surface codes with matching synthesis}, 
      author={Cody Jones},
      year={2024},
      journal={arXiv preprint arXiv:2408.12135}, 
}

@article{ye2026priortilt,
      title={{PriorTilt}: Decoding quantum LDPC codes with sparse perturbations of belief propagation priors},
      author={Ye, Min and Delfosse, Nicolas},
      year={2026},
      journal={arXiv preprint arXiv:2611.13373}
}

@book{nielsen2010quantum,
  title={Quantum Computation and Quantum Information: 10th Anniversary Edition},
  author={Nielsen, Michael A. and Chuang, Isaac L.},
  year={2010},
  publisher={Cambridge University Press}
}

@article{terhal2015quantum,
  title={Quantum Error Correction for Quantum Memories},
  author={Terhal, Barbara M.},
  journal={Reviews of Modern Physics},
  volume={87},
  number={2},
  pages={307--346},
  year={2015},
  doi={10.1103/RevModPhys.87.307}
}

@phdthesis{gottesman1997stabilizer,
  title={Stabilizer Codes and Quantum Error Correction},
  author={Gottesman, Daniel},
  school={California Institute of Technology},
  year={1997},
  note={arXiv:quant-ph/9705052}
}

@article{dennis2002topological,
  title={Topological Quantum Memory},
  author={Dennis, Eric and Kitaev, Alexei and Landahl, Andrew and Preskill, John},
  journal={Journal of Mathematical Physics},
  volume={43},
  number={9},
  pages={4452--4505},
  year={2002}
}

@article{fowler2012surface,
  title={Surface Codes: Towards Practical Large-Scale Quantum Computation},
  author={Fowler, Austin G. and Mariantoni, Matteo and Martinis, John M. and Cleland, Andrew N.},
  journal={Physical Review A},
  volume={86},
  number={3},
  pages={032324},
  year={2012}
}

@article{google2025below,
  title={Quantum Error Correction below the Surface Code Threshold},
  author={{Google Quantum AI and Collaborators}},
  journal={Nature},
  volume={638},
  pages={920--926},
  year={2025},
  doi={10.1038/s41586-024-08449-y}
}

@article{battistel2023realtime,
  title={Real-Time Decoding for Fault-Tolerant Quantum Computing: Progress, Challenges and Outlook},
  author={Battistel, Francesco and Chamberland, Christopher and Johar, Kauser and Overwater, Ramon W. J. and Sebastiano, Fabio and Skoric, Luka and Ueno, Yosuke and Usman, Muhammad},
  journal={Nano Futures},
  volume={7},
  number={3},
  pages={032003},
  year={2023}
}

@inproceedings{holmes2020nisq,
  title={{NISQ+}: Boosting Quantum Computing Power by Approximating Quantum Error Correction},
  author={Holmes, Adam and Jokar, Mohammad Reza and Pasandi, Ghasem and Ding, Yongshan and Pedram, Massoud and Chong, Frederic T.},
  booktitle={Proceedings of the ACM/IEEE 47th Annual International Symposium on Computer Architecture (ISCA)},
  pages={556--569},
  year={2020}
}

@inproceedings{das2022afs,
  title={{AFS}: Accurate, Fast, and Scalable Error-Decoding for Fault-Tolerant Quantum Computers},
  author={Das, Poulami and Pattison, Christopher A. and Manne, Srilatha and Carmean, Douglas M. and Svore, Krysta M. and Qureshi, Moinuddin and Delfosse, Nicolas},
  booktitle={Proceedings of the IEEE International Symposium on High-Performance Computer Architecture (HPCA)},
  pages={259--273},
  year={2022}
}

@article{breuckmann2021quantum,
  title={Quantum Low-Density Parity-Check Codes},
  author={Breuckmann, Nikolas P. and Eberhardt, Jens Niklas},
  journal={PRX Quantum},
  volume={2},
  number={4},
  pages={040101},
  year={2021},
  doi={10.1103/PRXQuantum.2.040101}
}

@article{bravyi2024high,
  title={High-Threshold and Low-Overhead Fault-Tolerant Quantum Memory},
  author={Bravyi, Sergey and Cross, Andrew W. and Gambetta, Jay M. and Maslov, Dmitri and Rall, Patrick and Yoder, Theodore J.},
  journal={Nature},
  volume={627},
  pages={778--782},
  year={2024},
  doi={10.1038/s41586-024-07107-7}
}

@article{gidney2021stim,
  title={Stim: A Fast Stabilizer Circuit Simulator},
  author={Gidney, Craig},
  journal={Quantum},
  volume={5},
  pages={497},
  year={2021},
  doi={10.22331/q-2021-07-06-497}
}

@article{derks2025designing,
  title={Designing Fault-Tolerant Circuits Using Detector Error Models},
  author={Derks, Peter-Jan H. S. and Townsend-Teague, Alex and Burchards, Ansgar G. and Eisert, Jens},
  journal={Quantum},
  volume={9},
  pages={1905},
  year={2025},
  doi={10.22331/q-2025-11-06-1905}
}

@article{higgott2025sparse,
  doi = {10.22331/q-2025-01-20-1600},
  url = {https://doi.org/10.22331/q-2025-01-20-1600},
  title = {Sparse {B}lossom: correcting a million errors per core second with minimum-weight matching},
  author = {Higgott, Oscar and Gidney, Craig},
  journal = {{Quantum}},
  issn = {2521-327X},
  publisher = {{Verein zur F{\"{o}}rderung des Open Access Publizierens in den Quantenwissenschaften}},
  volume = {9},
  pages = {1600},
  month = jan,
  year = {2025}
}

@ARTICLE{gallager1962low,
  author={Gallager, Robert G.},
  journal={IRE Transactions on Information Theory}, 
  title={Low-density parity-check codes}, 
  year={1962},
  volume={8},
  number={1},
  pages={21-28},
  doi={10.1109/TIT.1962.1057683}}

@book{pearl1988probabilistic,
  title={Probabilistic Reasoning in Intelligent Systems: Networks of Plausible Inference},
  author={Pearl, Judea},
  year={1988},
  publisher={Morgan Kaufmann}
}

@article{kschischang2001factor,
  title={Factor Graphs and the Sum-Product Algorithm},
  author={Kschischang, Frank R. and Frey, Brendan J. and Loeliger, Hans-Andrea},
  journal={IEEE Transactions on Information Theory},
  volume={47},
  number={2},
  pages={498--519},
  year={2001}
}

@article{chen2002near,
  title={Near Optimum Universal Belief Propagation Based Decoding of Low-Density Parity Check Codes},
  author={Chen, Jinghu and Fossorier, Marc P. C.},
  journal={IEEE Transactions on Communications},
  volume={50},
  number={3},
  pages={406--414},
  year={2002}
}

@article{poulin2008iterative,
  title={On the Iterative Decoding of Sparse Quantum Codes},
  author={Poulin, David and Chung, Yeojin},
  journal={Quantum Information and Computation},
  volume={8},
  number={10},
  pages={987--1000},
  year={2008}
}

@ARTICLE{wang2012enhanced,
  author={Wang, Yun-Jiang and Sanders, Barry C. and Bai, Bao-Ming and Wang, Xin-Mei},
  journal={IEEE Transactions on Information Theory}, 
  title={Enhanced Feedback Iterative Decoding of Sparse Quantum Codes}, 
  year={2012},
  volume={58},
  number={2},
  pages={1231-1241},
  doi={10.1109/TIT.2011.2169534}}

@article{raveendran2021trapping,
  title={Trapping Sets of Quantum {LDPC} Codes},
  author={Raveendran, Nithin and Vasi{\'c}, Bane},
  journal={Quantum},
  volume={5},
  pages={562},
  year={2021}
}

@ARTICLE{fossorier1995soft,
  author={Fossorier, M.P.C. and Shu Lin},
  journal={IEEE Transactions on Information Theory}, 
  title={Soft-decision decoding of linear block codes based on ordered statistics}, 
  year={1995},
  volume={41},
  number={5},
  pages={1379-1396},
  doi={10.1109/18.412683}}

@article{panteleev2021degenerate,
  doi = {10.22331/q-2021-11-22-585},
  url = {https://doi.org/10.22331/q-2021-11-22-585},
  title = {Degenerate {Q}uantum {LDPC} {C}odes {W}ith {G}ood {F}inite {L}ength {P}erformance},
  author = {Panteleev, Pavel and Kalachev, Gleb},
  journal = {{Quantum}},
  issn = {2521-327X},
  publisher = {{Verein zur F{\"{o}}rderung des Open Access Publizierens in den Quantenwissenschaften}},
  volume = {5},
  pages = {585},
  month = nov,
  year = {2021}
}

@article{roffe2020decoding,
  title={Decoding across the Quantum Low-Density Parity-Check Code Landscape},
  author={Roffe, Joschka and White, David R. and Burton, Simon and Campbell, Earl T.},
  journal={Physical Review Research},
  volume={2},
  number={4},
  pages={043423},
  year={2020},
  doi={10.1103/PhysRevResearch.2.043423}
}

@article{hillmann2025localized,
  title={Localized Statistics Decoding for Quantum Low-Density Parity-Check Codes},
  author={Hillmann, Timo and Berent, Lucas and Quintavalle, Armanda O. and Eisert, Jens and Wille, Robert and Roffe, Joschka},
  journal={Nature Communications},
  volume={16},
  pages={8214},
  year={2025},
  doi={10.1038/s41467-025-63214-7}
}

@article{wolanski2024ambiguity,
  title={Ambiguity Clustering: An Accurate and Efficient Decoder for {qLDPC} Codes},
  author={Wolanski, Stasiu and Barber, Ben},
  journal={arXiv preprint arXiv:2406.14527},
  year={2024}
}

@article{iolius2026almost,
  title={An Almost-Linear Time Decoding Algorithm for Quantum {LDPC} Codes under Circuit-Level Noise},
  author={{deMarti iOlius}, Antonio and {Etxezarreta Martinez}, Imanol and Roffe, Joschka and {Etxezarreta Martinez}, Josu},
  journal={npj Quantum Information},
  year={2026},
  doi={10.1038/s41534-026-01292-1},
  note={arXiv:2409.01440}
}

@INPROCEEDINGS{yao2024belief,
  author={Yao, Hanwen and Laban, Waleed Abu and Häger, Christian and Amat, Alexandre Graell i and Pfister, Henry D.},
  booktitle={2024 IEEE International Symposium on Information Theory (ISIT)}, 
  title={Belief Propagation Decoding of Quantum {LDPC} Codes with Guided Decimation}, 
  year={2024},
  volume={},
  number={},
  pages={2478-2483},
  doi={10.1109/ISIT57864.2024.10619083}}

@INPROCEEDINGS{ducrest2022stabilizer,
  author={Crest, Julien Du and Mhalla, Mehdi and Savin, Valentin},
  booktitle={2022 IEEE Information Theory Workshop (ITW)}, 
  title={Stabilizer Inactivation for Message-Passing Decoding of Quantum {LDPC} Codes}, 
  year={2022},
  volume={},
  number={},
  pages={488-493},
  doi={10.1109/ITW54588.2022.9965902}}

@article{old2023generalized,
  title={Generalized Belief Propagation Algorithms for Decoding of Surface Codes},
  author={Old, Josias and Rispler, Manuel},
  journal={Quantum},
  volume={7},
  pages={1037},
  year={2023}
}

@article{kuo2022exploiting,
  title={Exploiting Degeneracy in Belief Propagation Decoding of Quantum Codes},
  author={Kuo, Kao-Yueh and Lai, Ching-Yi},
  journal={npj Quantum Information},
  volume={8},
  pages={111},
  year={2022},
  doi={10.1038/s41534-022-00623-2}
}

@article{muller2025relay,
  title={Improved Belief Propagation Is Sufficient for Real-Time Decoding of Quantum Memory},
  author={M{\"u}ller, Tristan and Alexander, Thomas and Beverland, Michael E. and B{\"u}hler, Markus and Johnson, Blake R. and Maurer, Thilo and Vandeth, Drew},
  journal={arXiv preprint arXiv:2506.01779},
  year={2025}
}

@article{hehn2010multiple,
  title={Multiple-Bases Belief-Propagation Decoding of High-Density Cyclic Codes},
  author={Hehn, Thorsten and Huber, Johannes B. and Milenkovic, Olgica and Laendner, Stefan},
  journal={IEEE Transactions on Communications},
  volume={58},
  number={1},
  pages={1--8},
  year={2010}
}

@article{geiselhart2021automorphism,
  title={Automorphism Ensemble Decoding of {Reed-Muller} Codes},
  author={Geiselhart, Marvin and Elkelesh, Ahmed and Ebada, Moustafa and Cammerer, Sebastian and ten Brink, Stephan},
  journal={IEEE Transactions on Communications},
  volume={69},
  number={10},
  pages={6424--6438},
  year={2021}
}

@article{koutsioumpas2025automorphism,
  title={Automorphism Ensemble Decoding of Quantum {LDPC} Codes},
  author={Koutsioumpas, Stergios and Sayginel, Hasan and Webster, Mark and Browne, Dan E.},
  journal={arXiv preprint arXiv:2503.01738},
  year={2025}
}

@article{shutty2024efficient,
  title={Efficient Near-Optimal Decoding of the Surface Code through Ensembling},
  author={Shutty, Noah and Newman, Michael and Villalonga, Benjamin},
  journal={arXiv preprint arXiv:2401.12434},
  year={2024}
}

@article{gong2024toward,
  title={Toward Low-Latency Iterative Decoding of {QLDPC} Codes under Circuit-Level Noise},
  author={Gong, Anqi and Cammerer, Sebastian and Renes, Joseph M.},
  journal={arXiv preprint arXiv:2403.18901},
  year={2024}
}

@article{maan2026decoding,
  title={Decoding Correlated Errors in Quantum {LDPC} Codes},
  author={Maan, Arshpreet Singh and Garcia-Herrero, Francisco and Paler, Alexandru and Savin, Valentin},
  journal={Nature Communications},
  volume={17},
  pages={3965},
  year={2026},
  doi={10.1038/s41467-026-70556-3},
  note={arXiv:2510.14060}
}

@article{bascones2026scalable,
  title={A Scalable {FPGA} Architecture for Real-Time Decoding of Quantum {LDPC} Codes Using {GARI}},
  author={B{\'a}scones, Daniel and Maan, Arshpreet Singh and Savin, Valentin and Garcia-Herrero, Francisco},
  journal={arXiv preprint arXiv:2605.01035},
  year={2026}
}

@article{ryananderson2021realization,
  title = {Realization of Real-Time Fault-Tolerant Quantum Error Correction},
  author = {Ryan-Anderson, C. and Bohnet, J. G. and Lee, K. and Gresh, D. and Hankin, A. and Gaebler, J. P. and Francois, D. and Chernoguzov, A. and Lucchetti, D. and Brown, N. C. and Gatterman, T. M. and Halit, S. K. and Gilmore, K. and Gerber, J. A. and Neyenhuis, B. and Hayes, D. and Stutz, R. P.},
  journal = {Phys. Rev. X},
  volume = {11},
  issue = {4},
  pages = {041058},
  numpages = {29},
  year = {2021},
  month = {Dec},
  publisher = {American Physical Society},
  doi = {10.1103/PhysRevX.11.041058},
  url = {https://link.aps.org/doi/10.1103/PhysRevX.11.041058}
}

@article{bombin2006topological,
  title={Topological Quantum Distillation},
  author={Bombin, H{\'e}ctor and Martin-Delgado, Miguel A.},
  journal={Physical Review Letters},
  volume={97},
  number={18},
  pages={180501},
  year={2006}
}

@article{maurer2025realtime,
  title={Real-Time Decoding of the Gross Code Memory with {FPGAs}},
  author={Maurer, Thilo and B{\"u}hler, Markus and Kr{\"o}ner, Michael and Haverkamp, Frank and M{\"u}ller, Tristan and Vandeth, Drew and Johnson, Blake R.},
  journal={arXiv preprint arXiv:2510.21600},
  year={2025}
}

@article{chao2018quantum,
  title={Quantum Error Correction with Only Two Extra Qubits},
  author={Chao, Rui and Reichardt, Ben W.},
  journal={Physical Review Letters},
  volume={121},
  number={5},
  pages={050502},
  year={2018}
}

\end{document}